\documentclass[reprint, superscriptaddress, preprintnumbers, aps, prx,twocolumn]{revtex4-2}
\usepackage{amsmath}
\usepackage{bm}
\usepackage{graphicx}
\usepackage{mathrsfs}
\usepackage{amssymb}
\usepackage{braket}
\usepackage{multirow}
\usepackage[normalem]{ulem}
\usepackage{booktabs}
\usepackage{xcolor, color}
\usepackage[colorlinks, 
linkcolor=red,anchorcolor=green,citecolor=blue]{hyperref}
\usepackage{mathtools}
\usepackage[caption=false]{subfig}

\newcommand{\aln}[1]{\begin{equation}\begin{aligned}#1\end{aligned}\end{equation}}

\begin{document}
\setcounter{secnumdepth}{3}

\title{Emergent structure of the action landscape learned from data}

\author{Jinyang Li}
\email{jinyang.li@riken.jp}
\affiliation{RIKEN Center for Interdisciplinary Theoretical and Mathematical Sciences (iTHEMS), Wako, Saitama 351-0198, Japan}
\affiliation{KEK Theory Center, Institute of Particle and Nuclear Studies, KEK, Oho 1-1, Tsukuba, Ibaraki 305-0801, Japan}
\affiliation{Graduate University for Advanced Studies (SOKENDAI), Oho 1-1, Tsukuba, Ibaraki 305-0801, Japan}

\author{Yang-yang Tan}
\email{yangyang-tan@foxmail.com}
\affiliation{Institute for Physics of Intelligence, Graduate School of Science, The University of Tokyo, Bunkyo-ku, Tokyo 113-0033, Japan}
\affiliation{RIKEN Center for Interdisciplinary Theoretical and Mathematical Sciences (iTHEMS), Wako, Saitama 351-0198, Japan}

\author{Guoqing Zhang}
\affiliation{Advanced Materials Thrust, Function Hub, HKUST(GZ), Guangzhou, China}

\author{Satoshi Iso}
\email{satoshi.iso@riken.jp}
\affiliation{RIKEN Center for Interdisciplinary Theoretical and Mathematical Sciences (iTHEMS), Wako, Saitama 351-0198, Japan}
\affiliation{KEK Theory Center, Institute of Particle and Nuclear Studies, KEK, Oho 1-1, Tsukuba, Ibaraki 305-0801, Japan}

\author{Lingxiao Wang}
\email{lingxiao.wang@riken.jp}
\affiliation{RIKEN Center for Interdisciplinary Theoretical and Mathematical Sciences (iTHEMS), Wako, Saitama 351-0198, Japan}
\affiliation{Institute for Physics of Intelligence, Graduate School of Science, The University of Tokyo, Bunkyo-ku, Tokyo 113-0033, Japan}

\date{\today}
\preprint{RIKEN-iTHEMS-Report-26}

\begin{abstract}
Energy-based diffusion models probe the collective structure of complex data through a learned action functional. We investigate this functional across two-dimensional Ising configurations, human faces, and geographic map patches to determine how symmetry, geometry, and topology emerge in these energy landscapes. Deformations of the energy distribution under dataset transformations quantify symmetry breaking, recovering $\mathbb{Z}_2$ spin-inversion invariance and its field-induced breaking in the Ising model while separating approximate reflection and translation symmetries from broken ones in images. Locally, constrained energy minimization restores sparsely perturbed pixels, confirming that data configurations reside near local minima, while diagonal Hessian maps reveal interconnected spatial structures whose loop-dominated topology we characterize with Euler-characteristic filtrations. Finally, regression onto a local derivative expansion shows that terms through second order explain about two thirds of the face energy variance (saturating near $85\%$), whereas irreducible residuals and off-manifold flows point to nonlocal correlations. Together, these results establish an effective field-theoretic perspective on how diffusion models organize high-dimensional data.
\end{abstract}

\maketitle

\section{Introduction}

Deep generative models, such as normalizing flows~\cite{Rezende:2015ocs}, flow matching~\cite{Lipman:2023hef}, and diffusion models~\cite{yang2023diffusion}, reproduce high-dimensional data distributions with high fidelity; in physics, they sample lattice field configurations~\cite{Albergo:2019eim,Nicoli:2020njz,Cranmer:2023xbe,Kanwar:2020xzo,Wang:2020hji,Bauer:2024byr,Ihssen:2026njd} and model stochastic dynamics~\cite{Jiang:2021gsw,Tan:2026ifs,li2026learning}.
What such a model learns from data is far less clear, even at the level of its correlation functions~\cite{Aarts:2024rsl}.
Aggregate scores, such as sample quality and average likelihood, do not reveal which transformations leave the learned distribution invariant, where its probability concentrates, or how it ranks configurations, and representation learning, geometric deep learning, and physics-driven learning analyze or impose structure in the network rather than in the distribution~\cite{bengio2013representation,bronstein2021geometric,Aarts:2025gyp}.

Energy-based models are a natural starting point~\cite{lecun2006tutorial}.
They encode the distribution in a single scalar, $p(\phi)\propto e^{-E(\phi)}$, which for a field configuration $\phi(x)$ is a Boltzmann weight with Euclidean action $E$; in field theory, the invariances of the action are the symmetries, its minima the vacua, and its curvature governs the fluctuations~\cite{peskin2018introduction}.
Replacing the Hamiltonian of a statistical system by a neural network trained on raw configurations can extract its microscopic interactions and reproduce its phase structure~\cite{wang2020neural}.
Read as an action, a learned energy turns the question of what a model has learned into questions about symmetries, minima, fluctuations, and operator content, provided that the model reproduces the data well.
We therefore study energy-based diffusion models.
Diffusion models~\cite{sohl2015deep,ho2020denoising,song2019generative,song2020score,song2021maximum} are among the best-performing generative models for images~\cite{dhariwal2021diffusion,yang2023diffusion} and have become promising samplers of lattice field configurations~\cite{Wang:2023exq,Zhu:2025pmw,Aarts:2026zzr,Aarts:2026yim,Tan:2026ibs}. Whereas a standard diffusion model learns the score as an unconstrained vector field, which in general has a non-conservative component~\cite{horvat2024gauge}, in the energy-based form~\cite{salimans2021should,du2023reduce,aarts2025combining,Kanwar:2026prt} the network learns a scalar $S_\theta(\phi,t)$ whose negative gradient is the score, so that $p_t(\phi)\approx e^{-S_\theta(\phi,t)}/Z_t$ at every diffusion time $t$.
Generation is then driven by the gradient of a learned action, in analogy with stochastic quantization~\cite{Parisi:1980ys,Damgaard:1987rr}, as discussed for diffusion models in Refs.~\cite{Wang:2023exq,Wang:2026pmv}.
Its limit $S_\theta[\phi]$ at $t\to0$, which we call the learned action, encodes the data distribution itself.

\begin{figure*}[t]
    \centering
    \includegraphics{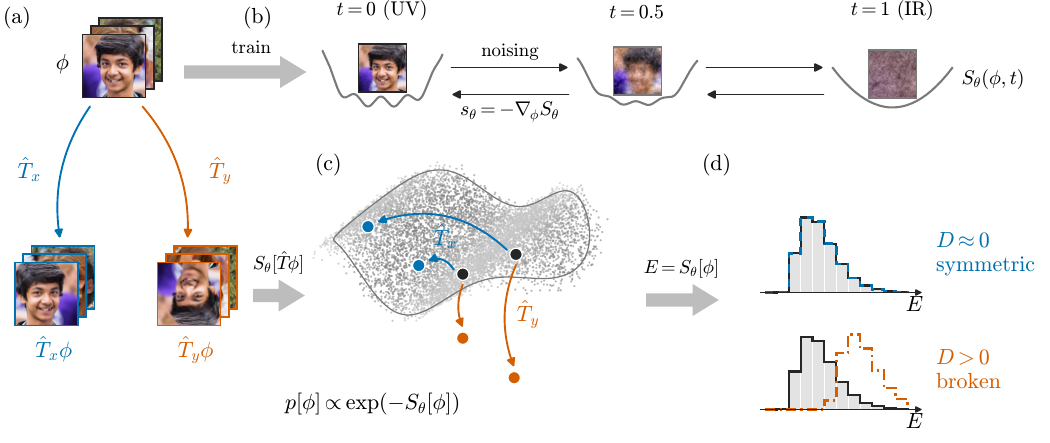}
    \caption{\textbf{Overview of symmetry detection.}
(a) Faces $\phi$ from the FFHQ training set and the same faces after the horizontal reflection $\hat{T}_x$ and the vertical reflection $\hat{T}_y$.
Each operation acts on the whole dataset.
(b) An energy-based renormalization-group diffusion model (RGDM) trained on the original faces alone learns the action $S_\theta(\phi,t)$.
Its forward process is an exact RG flow that coarse-grains the data distribution.
Modes with momentum $k\gtrsim\Lambda_t$ are gradually replaced by free-field fluctuations as the cutoff $\Lambda_t$ decreases with $t$, so that $S_\theta(\phi,t)$ flows from the data at $t=0$ (UV) to a Gaussian free field at $t=1$ (IR).
The reverse process is driven by the score $s_\theta=-\nabla_\phi S_\theta$.
(c) The manifold of learned action $S_\theta[\phi]=S_\theta[\phi,t\to0]$ with $p[\phi]\propto\exp(-S_\theta[\phi])$.
A symmetry operation maps data inside the data manifold/space, whereas a symmetry-breaking operation maps the relevant data to the out-of-manifold domain. 
(d) Spectra of the learned energy $E=S_\theta[\phi]$ over the training set, evaluated on $\phi$ (black, gray fill), $\hat{T}_x\phi$ (blue), and $\hat{T}_y\phi$ (vermillion).
The distance $D$ between the spectra $P(E)$ and $P_{\hat{T}}(E)$ of Eq.~\eqref{eq:spectrum}, measured by $D_{\mathrm{SKL}}$ or $D_{\mathrm{L2}}$, is close to zero for a symmetry and finite when the symmetry is broken.
The same procedure applies to Ising configurations and map patches.
Panels (b) to (d) are schematic. The measured FFHQ spectra are shown in Fig.~\ref{fig:E_dis_T}.
}
    \label{fig:roadmap}
\end{figure*}

The first structure we examine is the symmetry of the action~\cite{noether1983invariante}, which need not be visible in individual configurations: below the critical temperature, a typical configuration of the zero-field Ising model is magnetized, yet the ensemble is $\mathbb{Z}_2$ symmetric.
We therefore test whether a transformation $\hat{T}$ is a symmetry of the learned action by applying it to every configuration of a dataset and comparing the distributions of the learned energy $E=S_\theta[\phi]$, the energy spectra, before and after the transformation (Fig.~\ref{fig:roadmap}); a mismatch signals a broken symmetry, whereas a match is necessary but not sufficient for one.

Local geometry and spatial topology provide further views of this landscape. For face images, constrained minimization after sparse pixel perturbations probes the neighborhoods of training configurations, while diagonal Hessian maps measure the response to local changes. Euler-characteristic filtrations characterize the connected components and holes in these spatial response maps~\cite{adler2007random,carlsson2009topology}.

The action values also define an energy ordering across configuration space. We examine the lowest- and highest-energy training images and evaluate the learned face action on unrelated images and white noise. These comparisons connect the structure of the learned landscape to the relation between likelihood and input complexity observed in generative models~\cite{nalisnick2019deep,serra2020input}.

We study three types of data: the two-dimensional Ising model in a magnetic field $h$, whose Hamiltonian is known and $\mathbb{Z}_2$ symmetric only at $h=0$, and two complex datasets for which no action is known, human faces from the Flickr-Faces-HQ (FFHQ) dataset~\cite{karras2019style} and geographic map patches of the Tokyo area.
For the Ising data, the spectral mismatch under the spin flip is minimal at $h=0$ and grows with $|h|$, in qualitative agreement with the magnetization.
For faces and map patches, the spectrum is nearly unchanged under the horizontal reflection, consistent with an approximate symmetry, but shifted by the vertical reflection and, for maps, by rotations, while half-patch translations of the maps leave it nearly unchanged.
Training faces lie near local minima of the learned action, and their Hessian maps form network-like structures whose loop-dominated topology is robust across faces and much weaker in the grayscale images of the same faces.
The lowest- and highest-energy training images differ in visual complexity. For the face action, structured images from unrelated datasets have lower energies than training faces, whereas white noise has much higher energies.

As a supplementary characterization of the action, we examine a local derivative expansion motivated by local descriptions of data~\cite{2017JSP...168.1223L}. An expansion through second order explains about two thirds of the energy variance across faces, and the explained fraction saturates near $85\%$ at higher orders, leaving residuals that point to nonlocal correlations.
Together, these results provide an interpretable, field-theoretic perspective on what generative models learn from data, even when the underlying action is unknown.

Section~\ref{Sec.2} introduces the energy-based formulation and the learned action functional. Section~\ref{Sec.3} distinguishes symmetries of individual configurations from symmetries of the action, and Sec.~\ref{Sec.4} applies the energy-spectrum test to the three datasets. Section~\ref{Sec.5} studies the geometry, topology, and energy ordering of the learned landscapes. Section~\ref{sec:conclusion} concludes the paper. The appendices provide training and implementation details and supplementary analyses, including a local derivative expansion in Appendix~\ref{app:derivative_expansion}.

\section{From diffusion models to a learned action}
\label{Sec.2}
A diffusion model is specified by two choices: a forward process that gradually turns the data into noise, and a parametrization of the learned quantity that drives the reverse, generative process~\cite{sohl2015deep,ho2020denoising,song2019generative,song2020score,yang2023diffusion}.
We make both choices with the field-theoretic reading of the model in mind.
The learned quantity is a scalar energy rather than a score, so that the model provides an explicit effective action.
For the forward process, we use a real-space variance-preserving SDE for the Ising configurations and a renormalization-group diffusion model (RGDM)~\cite{masuki2025generative}, whose coarse-graining commutes with lattice reflections and rotations, for the image datasets (Appendix~\ref{sec:rgdm}).
In this section, we first review the basic mechanisms of diffusion models and energy-based diffusion models, and then show how an action-type functional constitutes a framework for studying the overall properties of datasets.

\subsection{Score-based diffusion models}
Let $\phi$ denote a configuration and $p_t(\phi)$ its probability density at diffusion time $t$.
For isotropic noise with an amplitude $g(t)$ independent of $\phi$, the forward stochastic differential equation (SDE) is
\begin{equation}
\mathrm{d}\phi = f(\phi,t)\,\mathrm{d}t + g(t)\,\mathrm{d}W_t,
\label{eq:forward_sde}
\end{equation}
where $f(\phi,t)$ is the drift and $W_t$ is a standard Wiener process in configuration space.
The corresponding reverse SDE is~\cite{anderson1982reverse,song2020score}
\begin{equation}
\mathrm{d}\phi
= \bigl[f(\phi,t)-g^2(t)\nabla_\phi\log p_t(\phi)\bigr]\,\mathrm{d}t
+ g(t)\,\mathrm{d}W_t.
\label{eq:reverse_sde}
\end{equation}
The forward process evolves from $t=0$ to $t=T$.
The reverse process evolves from $t=T$ to $t=0$, so $\mathrm{d}t<0$.
In Eq.~\eqref{eq:reverse_sde}, $W_t$ denotes a standard Wiener process defined in the reverse time direction.
The reverse SDE reproduces the marginal densities of the forward process in reverse order when the exact score $\nabla_\phi\log p_t(\phi)$ is used~\footnote{A deterministic probability flow ordinary differential equation can reproduce the same marginal densities. In this work, the sampler combines deterministic and stochastic updates to improve sample quality.}.

A neural network $s_\theta(\phi,t)$ is trained to approximate the score for all configurations and diffusion times. At fixed $t$, denoising score matching~\cite{vincent2011connection} rewrites the score-matching loss as
\aln{
\mathcal{L}_{\mathrm{SM}}(t)
={}&\int\mathrm{d}\phi\,p_t(\phi)\,
\bigl\|s_\theta(\phi,t)-\nabla_\phi\log p_t(\phi)\bigr\|^2\\
={}&\int\mathrm{d}\phi_0\,\mathrm{d}\phi_t\,p_0(\phi_0)\,q_t(\phi_t\mid\phi_0)\\
&\times\bigl\|s_\theta(\phi_t,t)-\nabla_{\phi_t}\log q_t(\phi_t\mid\phi_0)\bigr\|^2+C(t),
\label{eq:denoising_score_matching}
}
where $p_0$ is the data distribution, $q_t(\phi_t\mid\phi_0)$ is the transition density of the forward process, and $C(t)$ is independent of $\theta$. Training averages this loss over diffusion time with a time-dependent weight. Since $q_t(\phi_t\mid\phi_0)$ is Gaussian, its logarithmic gradient is proportional to the added noise, so the network effectively learns to denoise. After training, $s_\theta(\phi,t)\approx\nabla_\phi\log p_t(\phi)$~\cite{sohl2015deep,ho2020denoising,song2019generative,yang2023diffusion,song2020score,song2021maximum}.

Correspondingly, the probability density of the forward process obeys the Fokker--Planck equation~\cite{kadanoff2000statistical}
\begin{equation}
\partial_t p_t(\phi)
= -\nabla_\phi\cdot\bigl[f(\phi,t)p_t(\phi)\bigr]
+ \frac{g^2(t)}{2}\nabla_\phi^2 p_t(\phi).
\label{eq:SDE-PDE}
\end{equation}
During sample generation, the reverse process transforms a simple reference distribution, typically a Gaussian, into the data distribution.

\subsection{Energy-based diffusion models}

Energy-based diffusion models learn a scalar function $S_\theta(\phi,t)$ whose gradient determines the score~\cite{salimans2021should,horvat2024gauge,du2023reduce,aarts2025combining,Kanwar:2026prt}:
\begin{equation}
\begin{aligned}
s_\theta(\phi,t)&=-\nabla_\phi S_\theta(\phi,t) \\
&\approx\nabla_\phi\log p_t(\phi).
\end{aligned}
\end{equation}
In practice, we set $S_\theta(\phi,t)=|v_\theta(\phi,t)|^2$ to ensure nonnegativity (see Appendix~\ref{NNDetials} for architecture and training details).
The learned scalar function represents the probability density as
\aln{p_t(\phi) \approx \frac{1}{Z_t}e^{-S_\theta(\phi,t)},
\label{eq:proba}
}
where $Z_t=\int\mathrm{d}\phi\,e^{-S_\theta(\phi,t)}$~\footnote{The learned action is defined only up to a time-dependent additive constant, $S_\theta(\phi,t)\rightarrow S_\theta(\phi,t)+C(t)$. This changes the normalization to $Z_t\rightarrow e^{-C(t)}Z_t$, leaving both the score $-\nabla_\phi S_\theta$ and the normalized probability density unchanged. Absolute energies at different diffusion times are therefore not directly comparable.}.

For spatial data, the configuration is represented by a field $\phi(x)$, where $x$ denotes position.
In the continuum description, the partition function reads
\aln{Z_t=\int\mathcal{D}\phi\,e^{-S_\theta[\phi,t]},}
so that $S_\theta[\phi,t]$ plays the role of an effective action at diffusion time $t$.

The model represents the data distribution through the probability functional
\aln{p[\phi]=\lim_{t\to 0}\frac{1}{Z_t}e^{-S_\theta[\phi,t]}.}
We take the limit because the model is generally trained at $t>0$~\footnote{Fokker--Planck regularization provides a way to address this limitation~\cite{lai2023fp}.}.
We use $S_\theta[\phi]$ to denote $\lim_{t\to 0}S_\theta[\phi,t]$ and refer to this quantity as the learned action.

This object plays a central role in our formulation, as it provides a direct link between the learned data distribution and an action-functional description. Consequently, the statistical properties of the dataset can be analyzed through the language of field theory, where distributions are characterized by effective actions and partition functions.

\section{Symmetry at the data-point and action levels}
\label{Sec.3}
Generally speaking, the symmetry of a system can be understood at two distinct levels: the observed level and the intrinsic level. In what follows, we refer to these as the data-point level and the action level, respectively.

Symmetries at the data-point level are relatively straightforward to identify, as each individual data point explicitly encodes the full symmetry information. Typical examples include the symmetry group of a crystal lattice or the mirror symmetry of a butterfly.

In contrast, symmetries at the action level are often far more subtle. They usually remain hidden until the underlying physical dynamics or mathematical structure of the system is fully understood. Examples include the Earth--Moon orbital system~\footnote{It took centuries to understand the Earth--Moon orbit in terms of a highly symmetric action. The phase space of planetary motion can be understood as a symplectic reduction of $\mathbb{R}^6$ by the natural action of $SO(3)$ (for example, see Ref.~\cite{kostant1987symplectic}).}, the $U(1)_Y\times SU(2)_L\times SU(3)_c$ gauge structure of the Standard Model, and diffeomorphism invariance in general relativity.

Once the action has been learned from a dataset, studying it is equivalent to studying the distribution of the whole dataset, and the discussion of dataset symmetry becomes significantly more transparent.
We use the conventional notion of symmetry at the level of the action: a transformation $\hat{T}$, applied to every configuration $\phi(x)$, is a symmetry if
\aln{S_\theta[\hat{T}\phi]=S_\theta[\phi]
\label{sym_eq}}
for all configurations $\phi$.
Equivalently, the action learned from the transformed dataset $\{\hat{T}\phi_i\}$ coincides with $S_\theta$. The transformation need not belong to a group; all transformations used here preserve volume in configuration space, so no Jacobian factor arises.

\section{Probing symmetry through the energy spectrum}
\label{Sec.4}

The identification of symmetries from data has attracted growing attention in recent years~\cite{desai2022symmetry,santos2025learning,2026arXiv260324638D}. Most existing approaches rely either on symmetry-aware neural architectures with prescribed group structures~\cite{bronstein2021geometric,wang2022surprising,yang2025statistical} or on synthetic low-dimensional benchmark systems~\cite{desai2022symmetry,santos2025learning}. In contrast, we propose a data-driven framework in which symmetry is inferred directly from the learned energy landscape of an energy-based diffusion model.

The central idea follows naturally from the action-functional formulation introduced in Sec.~\ref{Sec.2}. Since the trained model encodes the data distribution through the learned action $S_\theta[\phi]$, any global symmetry of the dataset should be reflected in the statistical properties of the corresponding energy spectrum. Rather than analyzing individual samples, we therefore investigate how the distribution of learned energies changes under transformations applied to the entire dataset.

More concretely, Eq.~\eqref{sym_eq} implies that, after applying a symmetry transformation to the entire dataset, the corresponding energy distribution should remain unchanged.
For a dataset of $M$ configurations $\phi_i$, we define the energy spectrum under an operation $\hat{T}$ as
\aln{
P_{\hat{T}}(E)=\frac{1}{M}\sum_{i=1}^{M}\delta\bigl(E-S_\theta[\hat{T}\phi_i]\bigr),
\label{eq:spectrum}
}
and write $P(E)$ for the spectrum of the original data, for which $\hat{T}$ is the identity.
A symmetry then requires
\aln{
P_{\hat{T}}(E)=P(E).
}

In this way, symmetry detection can be reformulated as a comparison between energy distributions before and after applying dataset-level transformations. Symmetry-preserving transformations leave the spectrum invariant, whereas symmetry-breaking transformations induce measurable deformations~\footnote{The converse does not hold: equal spectra do not imply $S_\theta[\hat{T}\phi]=S_\theta[\phi]$ configuration by configuration. In particular, if the data distribution is invariant under a volume-preserving $\hat{T}$, the two spectra coincide for any function $S_\theta$. A mismatch therefore signals a broken symmetry, while a match is consistent with a symmetry within the finite-sample resolution of the test.}.

In this section, we use this property to study the $\mathbb{Z}_2$ symmetry of the Ising model, the reflections of human faces (FFHQ), and the reflections, rotations, and translations of map patches of the Tokyo area.
To quantify the mismatch, we employ the symmetrized Kullback--Leibler (SKL) divergence and the L2 distance, which capture the information-theoretic divergence and the geometric distance between distributions and thus provide complementary measures of symmetry breaking:
\aln{
D_{\mathrm{SKL}}(P \,\|\, Q)
={}&
\frac{1}{2}
\int \mathrm{d}x\;
\Bigl[
P(x)\log\frac{P(x)}{Q(x)}
\\
&+
Q(x)\log\frac{Q(x)}{P(x)}
\Bigr]
\label{eq:dskl}
}
and
\aln{
D_{\mathrm{L2}}(P \,\|\, Q)
=
\int \mathrm{d}x\;
\left[
P(x)-Q(x)
\right]^2,
}
where $P(x)$ and $Q(x)$ are two different probability distributions. A roadmap of how we use the energy-based model to probe symmetry as an overall property of datasets can be found in Fig.~\ref{fig:roadmap}.

For the Ising data, we train a magnetic-field-conditioned energy-based diffusion model whose forward process is a variance-preserving SDE in real space (Appendix~\ref{NNDetials:ising}). For the face and map data, we employ RGDM~\cite{masuki2025generative} (Appendix~\ref{sec:rgdm}) as the underlying energy-based model; its forward process commutes with the reflections and rotations tested below. RGDM belongs to a broader line of work connecting the renormalization group with machine learning~\cite{beny2013deep,mehta2014exact,cotler2023renormalizing,Ihssen:2025ybn,Masuki:2026qfw,Tan:2026bqn,Masuki:2026lex}, which also includes scale-resolved evaluations of generative samplers~\cite{Iso:2026giq}.

\subsection{Explicit symmetry breaking in the Ising model}

Before applying the energy-spectrum analysis to complex real-world datasets,
we first consider the Ising model as a controlled example in which the
underlying symmetry and its explicit breaking are known analytically,
as in earlier work that learned the Hamiltonian of a two-dimensional spin system from its configurations~\cite{wang2020neural}.
This provides a direct test of whether the learned action can
identify symmetry breaking purely from the deformation of its energy
spectrum.

We consider the 2D Ising model in an external magnetic field,
\begin{equation}
    H_h[s]
    =
    -J\sum_{\langle i,j\rangle}s_i s_j
    -h\sum_i s_i,
    \qquad s_i=\pm1,
\end{equation}
where $J$ denotes the nearest-neighbor coupling and $h$ is the external
magnetic field. Under the global spin-flip transformation 
$s_i\rightarrow -s_i$, the Hamiltonian transforms as
\begin{equation}
    H_h[-s]=H_{-h}[s].
\end{equation}
Therefore, at zero magnetic field,
\begin{equation}
    H_0[-s]=H_0[s],
\end{equation}
and the system possesses an exact global $\mathbb{Z}_2$ spin-inversion
symmetry. A nonzero external field explicitly breaks this symmetry by
energetically favoring one magnetization sector over the other.

Within the energy-based description introduced above, we evaluate the
learned action on the original spin configurations and their
globally flipped counterparts,
\begin{equation}
    E_\theta(s)=S_\theta[s],
    \qquad
    E_\theta(-s)=S_\theta[-s].
\end{equation}
For each value of the external field $h$, we construct the corresponding
energy distributions
\begin{equation}
\begin{aligned}
    P_h(E)
    &=
    \bigl\langle\delta\bigl(E-E_\theta(s)\bigr)\bigr\rangle_h,
    \\
    P_{h,\hat{T}_z}(E)
    &=
    \bigl\langle\delta\bigl(E-E_\theta(-s)\bigr)\bigr\rangle_h,
\end{aligned}
\end{equation}
where $\langle\cdots\rangle_h$ is the average over configurations sampled
at field $h$. These are the spectra of Eq.~\eqref{eq:spectrum} for the
ensemble at field $h$, with $\hat{T}$ the identity and the global spin
flip $\hat{T}_z s=-s$, respectively.
We quantify their difference using the symmetrized KL divergence
$D_{\mathrm{SKL}}$ defined in Eq.~\eqref{eq:dskl}. At $h=0$, both magnetization sectors are equally represented in the ensemble, so the two distributions must coincide. At $h\neq0$, a finite spectral mismatch develops only if the learned action resolves the explicit breaking of the symmetry. Details of the training can be found in Appendix~\ref{NNDetials:ising}.

\begin{figure}[htbp]
    \centering
    \includegraphics{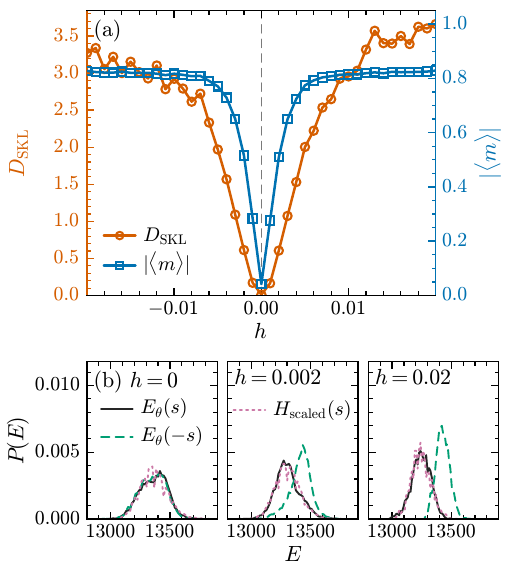}
    \caption{Detection of $\mathbb{Z}_2$ symmetry breaking in the Ising model under
    an external magnetic field $h$ at $T=2.20$, slightly lower than the critical temperature $T_c\approx2.27$~\cite{onsager1944crystal}.
    (a) The symmetrized Kullback--Leibler divergence $D_{\mathrm{SKL}}$
    between $P_h(E)$ and $P_{h,\hat{T}_z}(E)$ (orange) and the absolute
    ensemble-averaged magnetization $|\langle m\rangle|$ (blue).
    $D_{\mathrm{SKL}}$ reaches its minimum near $h=0$, where the explicit breaking of the global
    spin-inversion symmetry vanishes, and increases as the external
    field explicitly breaks it.
    (b) $P_h(E)$ and $P_{h,\hat{T}_z}(E)$ at $h=0$, $0.002$ and $0.02$.
    They coincide at $h=0$, start to separate at $h=0.002$ and are well
    separated at $h=0.02$, where $|\langle m\rangle|$ has saturated.
    The spectra at $-h$ are those at $h$ with the two curves exchanged,
    since $H_h[-s]=H_{-h}[s]$.
    The dash-dotted curve $H_{\mathrm{scaled}}(s)$ is the spectrum of the Ising
    Hamiltonian on the same configurations, linearly rescaled to the mean
    and standard deviation of $E_\theta(s)$.
    }
    \label{fig:ising_dskl_magnetization}
\end{figure}

To compare this spectral characterization with a conventional physical
observable, we also compute the ensemble-averaged magnetization
\begin{equation}
    \langle m\rangle=\Bigl\langle\frac{1}{N}\sum_{i=1}^{N}s_i\Bigr\rangle_h,
\end{equation}
where $N$ is the number of spins, and show its absolute value
$|\langle m\rangle|$ as a function of $h$ in
Fig.~\ref{fig:ising_dskl_magnetization}(a).

As shown in Fig.~\ref{fig:ising_dskl_magnetization}(a),
$D_{\mathrm{SKL}}$ develops a pronounced minimum around $h=0$.
At this point, the learned energy distributions of $s$ and $-s$ become
nearly indistinguishable, consistent with the exact
$\mathbb{Z}_2$ symmetry of the zero-field Ising model. As the magnitude
of the external field increases, the two distributions progressively
separate (Fig.~\ref{fig:ising_dskl_magnetization}(b)) and the spectral divergence increases, indicating that the
learned action is sensitive to the explicit breaking of spin-inversion
symmetry.

The same symmetry-breaking behavior is reflected in the magnetization.
Near $h=0$, positive and negative magnetization configurations contribute
approximately symmetrically to the ensemble, leading to a small value of
$|\langle m\rangle|$. The qualitative agreement
between the field dependence of $D_{\mathrm{SKL}}$ and that of the
magnetization demonstrates that the deformation of the learned energy
spectrum provides a direct statistical signature of the underlying
symmetry breaking.
\subsection{Reflection symmetry in human-face data}
On real-world data, we first train the model on the open-source FFHQ dataset~\cite{karras2019style}. The operations $\hat{T}_x$ and $\hat{T}_y$ denote the horizontal and vertical reflections of the images, respectively. In the task of face generation, a horizontal reflection transformation over the whole dataset would not significantly affect the performance of a trained model. Consequently, we expect the horizontal reflection $\hat{T}_x$ to be an approximate symmetry operation of the face dataset. 

However, vertical reflection ($\hat{T}_y$) is different. We observe that all faces generated by the trained model and the faces in the dataset are consistently upright and appropriately aligned. As a result, applying the vertical reflection $\hat{T}_y$ would map the data distribution to an unseen and out-of-distribution manifold, thereby violating the distribution under which the neural network was trained.

\begin{figure}[htbp]
    \centering
    \includegraphics{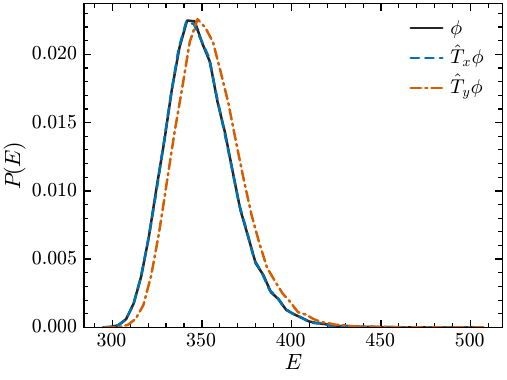}
    \caption{Energy spectra of the training faces under the reflections $\hat{T}_x$ and $\hat{T}_y$.  $P$ and $P_{\hat{T}_x}$ are well aligned, indicating that the horizontal transformation $\hat{T}_x$ preserves the learned data distribution. In contrast, the distribution $P_{\hat{T}_y}$ exhibits a clear mismatch.
The global shift observed in $P_{\hat{T}_y}$ can be interpreted as corresponding to excited states in the energy landscape. More details can be found in Sec.~\ref{APP:HL_ana}.
}
    \label{fig:E_dis_T}
\end{figure}

To give a concrete statement on the operations mentioned above, we perform both $\hat{T}_x$ and $\hat{T}_y$ over the whole training dataset and use the trained model to map all the data into energy points. The energy spectrum is shown in Fig.~\ref{fig:E_dis_T} and a corresponding divergence/distance between spectra can be found in Table~\ref{tab:ffhq_symmetry_dskl}.

As shown in Fig.~\ref{fig:E_dis_T}, the energy distributions corresponding to the original dataset and its horizontally reflected counterpart ($\hat{T}_x$) are well aligned, indicating that the horizontal reflection acts as an approximate symmetry of the face data distribution at the action level. In contrast, the vertical reflection ($\hat{T}_y$) induces a pronounced shift in the energy distribution, signaling a clear mismatch between the transformed data and the learned energy landscape.

\begin{table}[htbp]
\centering
\caption{$D_{\mathrm{SKL}}$ and $D_{\mathrm{L2}}$ values under different symmetry operations for the FFHQ dataset }
\label{tab:ffhq_symmetry_dskl}
\begin{tabular}{lcc}
\toprule
Symmetry Operation & $D_{\mathrm{SKL}}/10^{-2}$ & $D_{\mathrm{L2}}/10^{-2}$ \\
\midrule
Reflection (x-direction) & 0.1265 & 0.0017 \\
Reflection (y-direction) & 4.9047 & 1.3607 \\
\bottomrule
\end{tabular}
\end{table}

This discrepancy reveals that $\hat{T}_y$ breaks the intrinsic symmetry of the dataset distribution, effectively mapping the data to an out-of-distribution manifold. These results show that the energy-based diffusion model distinguishes symmetry-preserving from symmetry-breaking transformations directly from data, without any explicit supervision.

\subsection{Discrete and continuous spatial symmetries in map patches}

\begin{figure*}[htbp]
    \centering
    \subfloat[Full map of the Tokyo area. Its size is $W\times H=46848\times57344$ pixels, covering longitudes from $139^\circ\,\mathrm{E}$ to $140^\circ\,\mathrm{E}$ and latitudes from $35^\circ\,\mathrm{N}$ to $36^\circ\,\mathrm{N}$.]{%
        \includegraphics[height=0.52\textwidth]{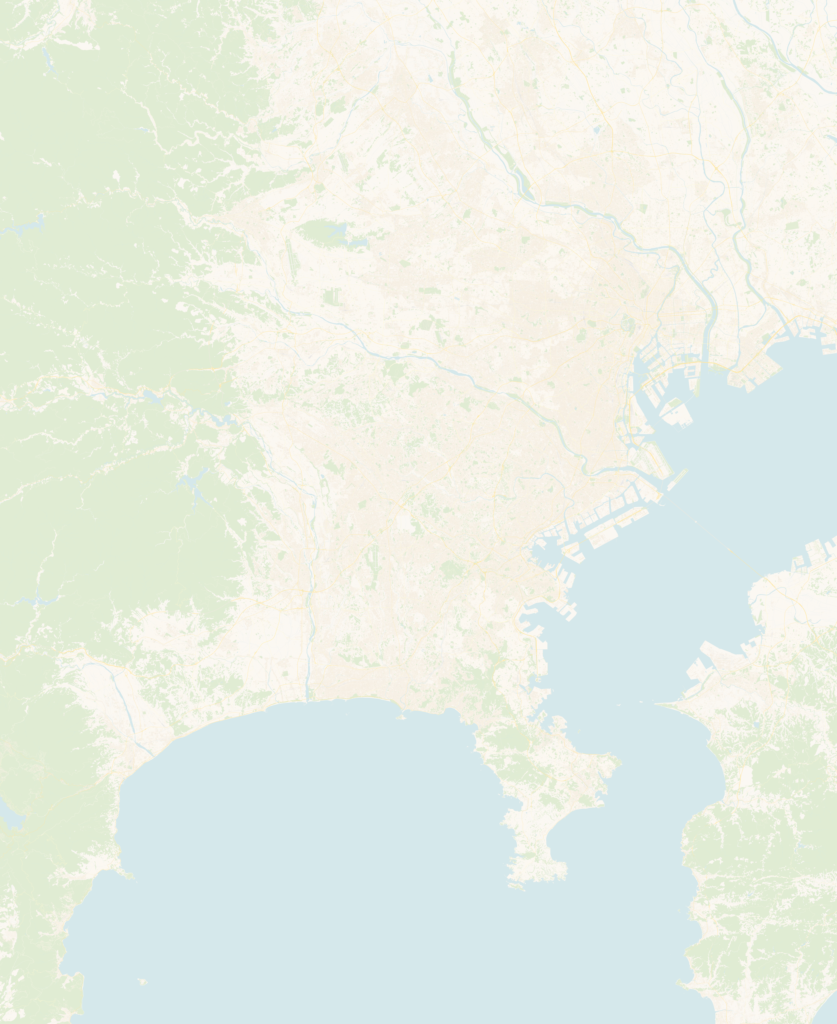}%
    }%
    \hfill
    \subfloat[Sixteen random samples from the map box. Each patch of $W\times H=128\times128$ pixels is cropped from the full map. The full dataset contains 500,000 samples.]{%
        \includegraphics[height=0.52\textwidth]{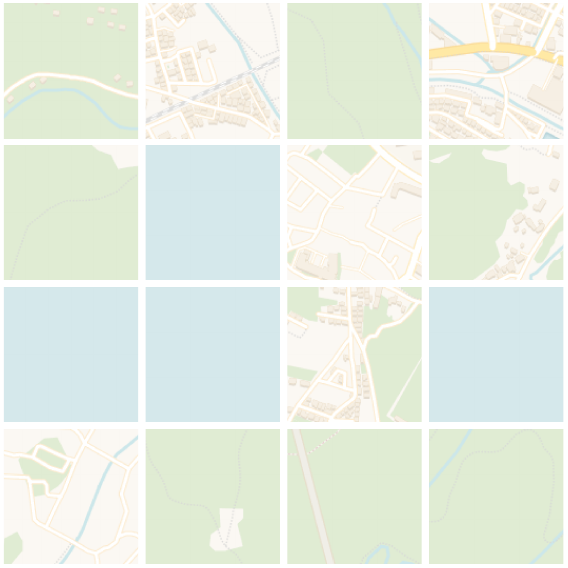}%
    }
    \caption{Thumbnail of the full map box around Tokyo and 16 examples of cropped patches.}
    \label{fig:tokyo}
\end{figure*}

Within the same analytical framework, we further examine reflectional, rotational, and translational symmetry across the Tokyo area. The dataset is constructed based on a defined geographic bounding box, covering longitudes from $139^\circ\,\mathrm{E}$ to $140^\circ\,\mathrm{E}$ and latitudes from $35^\circ\,\mathrm{N}$ to $36^\circ\,\mathrm{N}$. From this region, we randomly crop 500,000 patches of $128\times128$ pixels (see Fig.~\ref{fig:tokyo}). The total number of pixels in the resulting dataset remains on the same order of magnitude as that of the full map, allowing it to statistically capture and represent the underlying spatial distribution within the selected area~\footnote{Map images of Tokyo and its surroundings ($139^\circ\text{--}140^\circ\,\mathrm{E}$, $35^\circ\text{--}36^\circ\,\mathrm{N}$) were obtained from CARTO's label-free Voyager basemap, based on OpenStreetMap data. Tiles were retrieved at zoom level~16 using \texttt{contextily} and randomly cropped into square patches to construct the dataset.}.

\begin{figure}[htbp]
    \centering
    \includegraphics{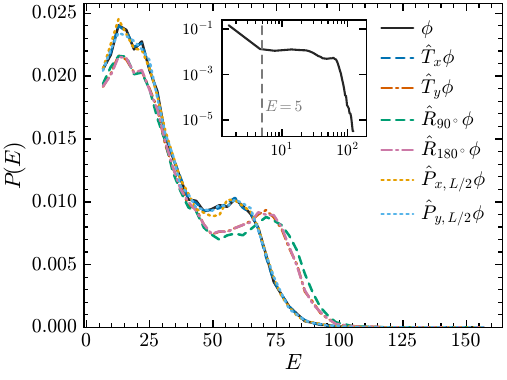}
    \caption{Energy spectra of the Tokyo map patches with $E>5$ under the reflections $\hat{T}_x$ and $\hat{T}_y$, the rotations $\hat{R}_{90^\circ}$ and $\hat{R}_{180^\circ}$, and the translations $\hat{P}_{x,L/2}$ and $\hat{P}_{y,L/2}$.
    The spectra of $\hat{T}_x\phi$, $\hat{P}_{x,L/2}\phi$ and $\hat{P}_{y,L/2}\phi$ follow that of the original patches $\phi$.
    $\hat{T}_y$ and $\hat{R}_{180^\circ}$ give the same shifted spectrum, so their curves overlap.
    $\hat{R}_{90^\circ}$ shifts the spectrum further.
    The inset shows $P(E)$ of all original patches on logarithmic axes, and the dashed line marks $E=5$.}
    \label{fig:E_dis_map_sym}
\end{figure}

After training, we investigate how different symmetry operations influence the energy spectrum of the learned action $S_\theta$.
We apply the reflections $\hat{T}_x$ and $\hat{T}_y$ along the $x$ and $y$ directions, the rotations $\hat{R}_{90^\circ}$ and $\hat{R}_{180^\circ}$, and the translations $\hat{P}_{x,L/2}$ and $\hat{P}_{y,L/2}$ by $L/2=64$ pixels.
The translated patches are cropped again from the full map at the shifted longitudes and latitudes.
Nearly half of the patches have $E<5$ (inset of Fig.~\ref{fig:E_dis_map_sym}).
They are almost uniform areas, mostly water and forest (see Sec.~\ref{APP:HL_ana}).
A uniform patch is unchanged by reflections and rotations, so these patches would only dilute the difference between spectra.
We therefore compare the spectra for $E>5$.
The results are shown in Fig.~\ref{fig:E_dis_map_sym}. The corresponding divergences are listed in Table~\ref{tab:tokyo_symmetry_dskl}. From these observations, we can conclude that the spatial distribution in Tokyo exhibits symmetry under reflection along the $x$-direction and translation along both the $x$ and $y$ directions, while it does not display symmetry under reflection along the $y$-direction or under rotational transformations.
The spectra of $\hat{R}_{180^\circ}$ and $\hat{T}_y$ coincide.
This agrees with $\hat{R}_{180^\circ}=\hat{T}_x\hat{T}_y$.
If $\hat{T}_x$ is a symmetry of the data, $\hat{R}_{180^\circ}$ and $\hat{T}_y$ must give the same spectrum.

The different spectra under horizontal and vertical reflections indicate a directional bias in the map images. This bias may arise from solar influences on urban layouts, north-up rendering conventions such as building shading and map styling, or the coastline geometry of the selected region.

\begin{table}[htbp]
\centering
\caption{$D_{\mathrm{SKL}}$ and $D_{\mathrm{L2}}$ values under different symmetry operations for the Tokyo dataset (evaluated on the high-energy region $E>5$).}
\label{tab:tokyo_symmetry_dskl}
\begin{tabular}{lcc}
\toprule
Symmetry Operation & $D_{\mathrm{SKL}}/10^{-2}$ & $D_{\mathrm{L2}}/10^{-4}$ \\
\midrule
Reflection (x-direction) & 0.1768 & 0.0146 \\
Reflection (y-direction) & 5.9895 & 5.0851 \\
Translation (x-direction, $L/2$) & 0.3021 & 0.1257 \\
Translation (y-direction, $L/2$) & 0.2202 & 0.1220 \\
Rotation ($90^\circ$) & 8.1004 & 6.4320 \\
Rotation ($180^\circ$) & 5.9172 & 5.1434 \\
\bottomrule
\end{tabular}
\end{table}

\section{Geometry and topology of the learned action landscape}
\label{Sec.5}
Beyond symmetry properties, the learned action landscape also contains rich geometric and topological information about the underlying data distribution. Since the energy function organizes configurations according to their probability and structural complexity, one may naturally investigate local minima, second-order responses, and global topological structures encoded in the landscape itself. In this section, we explore these properties through Hessian analysis and Euler-characteristic filtrations with explicit examples.

\subsection{Training data near local minima}
Equation~\eqref{eq:proba} implies that the value of 
$
E = S_\theta[\phi]
$
reflects the relative probability of a configuration $\phi$ appearing in the trained dataset. Since the diffusion model learns a distribution that closely mimics the original data distribution, we expect samples from the training set to possess lower energy than perturbed or abrupt configurations. Consequently, the data points are expected to lie near local minima of the learned action.

To verify this picture, we performed the following experiment. We randomly perturbed 100 different pixels while freezing the remaining degrees of freedom, and then minimized the learned action by optimizing only the perturbed pixels.

\begin{figure*}[htbp]
    \centering
    \includegraphics{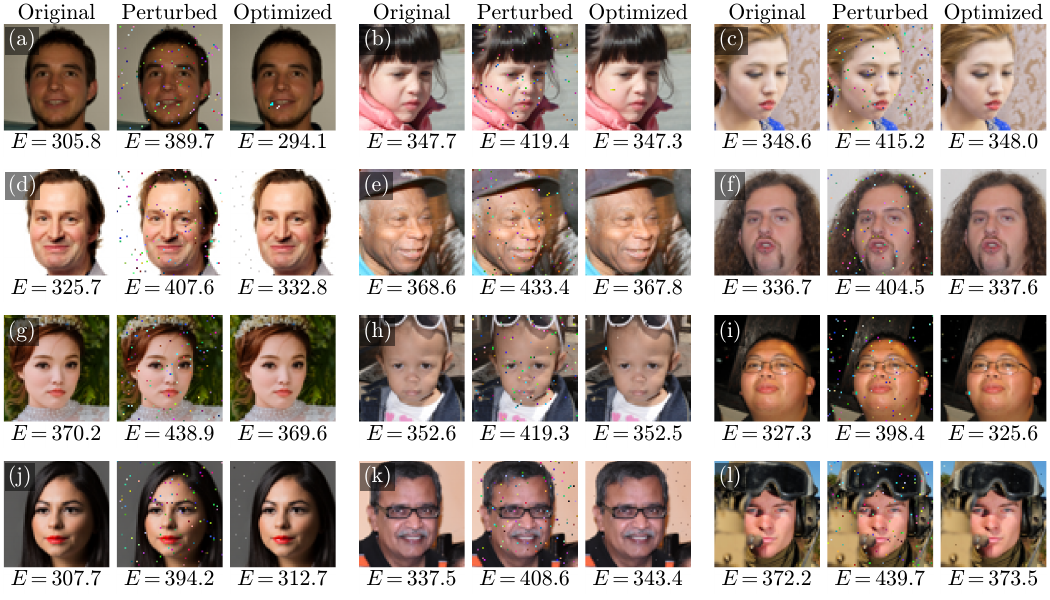}
\caption{Restoration of randomly perturbed images through learned action minimization.
For each triplet, the left panel shows the original image, the middle panel shows the image after random perturbation of 100 pixels, and the right panel shows the restored image obtained by minimizing the learned action while freezing all other degrees of freedom. The restored configurations recover the original images with nearly identical energy values, indicating that the training configurations lie near local minima along the perturbed directions.
}
    \label{pic:restore}
\end{figure*}

The results are shown in Fig.~\ref{pic:restore}. We found that almost all images were restored to configurations very close to the original ones, with approximately the same energy. This observation suggests that the training configurations $\phi_i$ lie near local minima of the learned action along the perturbed directions, where $\delta S_\theta[\phi_i]/\delta\phi(x)\approx0$ at the perturbed pixels $x$.

\subsection{Hessian structure and topology}

We further study the second-order derivative of the learned action with respect to the RGB unit directions at each data point, which is described by the Hessian matrix in color unit directions:
\begin{equation}
H_i(x,y)= \frac{\delta^2 S_\theta[\phi_i]}
{\delta \vec{\phi}_c(x)\,\delta \vec{\phi}_c(y)},
\end{equation}
where 
\[
\vec{\phi}_c(x) = (\phi_r(x),\phi_g(x),\phi_b(x)).
\]

\begin{figure}[htbp]
    \centering
    \includegraphics{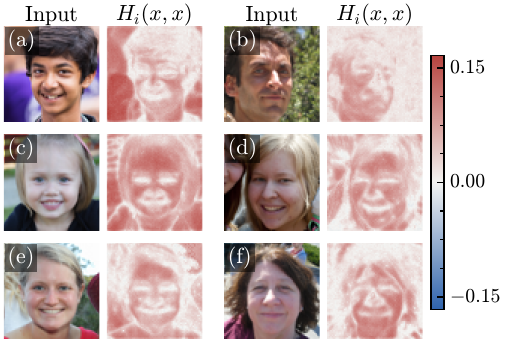}
\caption{Examples of the diagonal components of the Hessian matrix, $H_i(x,x)$, evaluated on different facial images. 
The left panels show the original input images, while the right panels display the corresponding second-order response maps of the learned action. 
These Hessian response surfaces preserve the underlying facial structures and highlight regions that are most sensitive to local pixel perturbations. 
The color scale represents the magnitude and sign of the second-order response.
}
    \label{fig:2-orderD}
\end{figure}

\begin{figure*}[htbp]
    \centering

    \subfloat[Euler characteristic obtained from the sensitivity.\label{fig:Euler_topo_chi}]{%
        \includegraphics[width=0.48\textwidth]{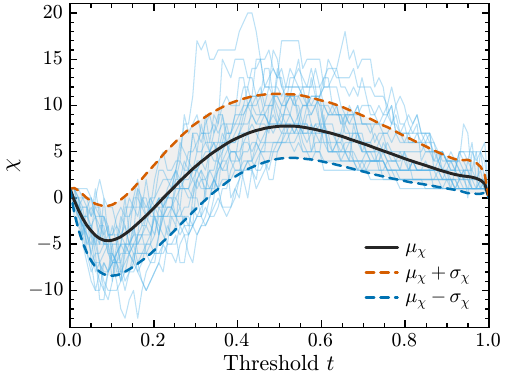}%
    }%
    \hfill
    \subfloat[Euler characteristic obtained from grayscale processing.\label{fig:Euler_topo_grayscale}]{%
        \includegraphics[width=0.48\textwidth]{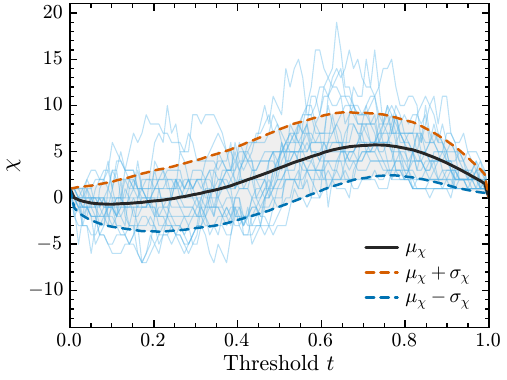}%
    }

    \caption{Comparison of the Euler characteristic $\chi$ of the Hessian-induced
    two-dimensional surface as a function of the filtration threshold $t$
    for (a) the sensitivity results and (b) grayscale processing.
    The thin colored curves denote individual data samples, while the thick
    black curve represents the ensemble average $\mu_{\chi}$.
    The red and blue dashed curves indicate $\mu_{\chi}\pm\sigma_{\chi}$,
    where $\sigma_{\chi}$ is the standard deviation over the dataset.
    In the sensitivity results, $\chi$ is negative at small thresholds, where the superlevel set forms a network with many holes, and positive at intermediate thresholds, where it breaks into many separate components (see the Betti curves in Fig.~\ref{fig:betti_curves}). In the grayscale results, the negative minimum is much shallower.}
    \label{fig:Euler_topo}
\end{figure*}

Since all data points approximately lie around local minima, the diagonal component $H_i(x,x)$ reflects the sensitivity of the learned action to a perturbation at a single pixel; its meaning for a lattice action is derived analytically in Appendix~\ref{Sec.sensi}. Moreover, because $H_i(x,x)$ has the same dimensionality as the original data, we can transform the original data into a two-dimensional surface that preserves the underlying structure of the human face (see Fig.~\ref{fig:2-orderD}). We then compute the Euler characteristic~\cite{adler2007random} on this two-dimensional surface, a tool of topological data analysis that has been applied in physics to cosmological fields, the string landscape, phase transitions, and lattice gauge fields~\cite{Cole:2017kve,Cole:2018emh,Cole:2020hjx,Sale:2021xsq,Sale:2022qfn,Crean:2024nro}. The corresponding results are shown in Fig.~\ref{fig:Euler_topo_chi}.

The Euler characteristic exhibits a non-monotonic dependence on the filtration threshold. 
Starting from small thresholds, $\chi$ first decreases rapidly and reaches a negative minimum.
There, the superlevel set forms a network with many holes: $\beta_1$ peaks near a threshold of $0.1$, while $\beta_0$ stays small (Fig.~\ref{fig:betti_curves}). As the threshold increases further, the holes disappear and the set breaks into many separate components, with $\beta_0$ peaking near $0.5$, so that $\chi$ rises to positive values. 

To check that the Hessian maps carry information beyond the pixel intensities of the image itself, we further compare them with the results obtained using grayscale processing (Fig.~\ref{fig:Euler_topo_grayscale}). The sensitivity results exhibit a clear network-like structure, whereas the grayscale results show only a shallow minimum of $\chi$. This contrast suggests that the sensitivity captures structural information that is not directly reflected in the grayscale data.

Although individual samples exhibit noticeable fluctuations, the averaged curve demonstrates remarkably consistent behavior across the dataset. This indicates that the second-order response encoded in the Hessian matrix contains stable topological information associated with the intrinsic geometric organization of human-face data. The relatively narrow variance band around the mean curve further suggests that these topological features are robust against sample-to-sample variations. More details can be found in Appendix~\ref{app:euler_topology}.

\subsection{Energies of out-of-distribution inputs}
\begin{figure}[htbp]
    \centering
    \includegraphics{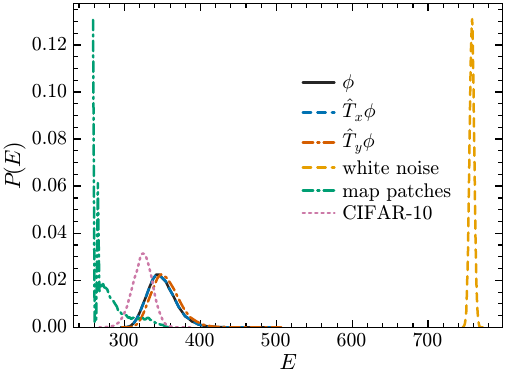}
    \caption{Spectra of unrelated data in the FFHQ experiment.
The energy distributions are evaluated by projecting different datasets onto the learned FFHQ energy landscape. The CIFAR-10 dataset~\cite{krizhevsky2009learning} is included for comparison. Compared to the training faces, structured but unrelated data (CIFAR-10 images and map patches) are assigned lower energies, while white noise is assigned much higher energies. 
}
    \label{fig:E_dis_T_noise}
\end{figure}

The learned action is defined on the whole configuration space, so it assigns an energy to any input, including inputs far from the training data. We therefore evaluate the FFHQ action on unrelated datasets and on white noise (Fig.~\ref{fig:E_dis_T_noise}). Structured but unrelated images (CIFAR-10 images~\cite{krizhevsky2009learning} and Tokyo map patches) receive lower energies than the training faces, whereas white noise receives much higher energies. The energy thus reflects the structural complexity of an input rather than its membership in the training distribution, as reported for likelihood-based generative models~\cite{nalisnick2019deep,serra2020input}.

\subsection{Lowest- and highest-energy configurations}
\label{APP:HL_ana}

\begin{figure}[htbp]
    \centering
    \includegraphics{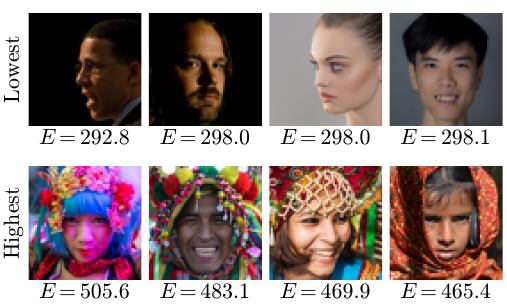}
    \caption{Four highest/lowest energy faces in the training set.
The top row shows samples with the lowest energy, which typically exhibit simpler structures and smoother textures. In contrast, the bottom row presents the highest-energy samples, characterized by richer details, complex decorations, and diverse lighting conditions. This comparison illustrates that the learned energy function effectively organizes data according to structural complexity, assigning lower energy to regular and less intricate patterns, and higher energy to more complex and information-rich instances.
}
    \label{fig:HLpics}
\end{figure}

Here we show the four samples with the highest energy and the four samples with the lowest energy from the distribution (Fig.~\ref{fig:HLpics}). 
It can be observed that these faces exhibit distinct visual patterns. 
In particular, high-energy samples tend to appear more visually cluttered compared with the low-energy samples, which intuitively aligns with human perceptual expectations. Also, from the field theory perspective, the energy can be seen as indicating how much decoration is excited from a plain face configuration. These observations are consistent with Ref.~\cite{li2026kinetic}.

\begin{figure*}[htbp]
    \centering
    \includegraphics{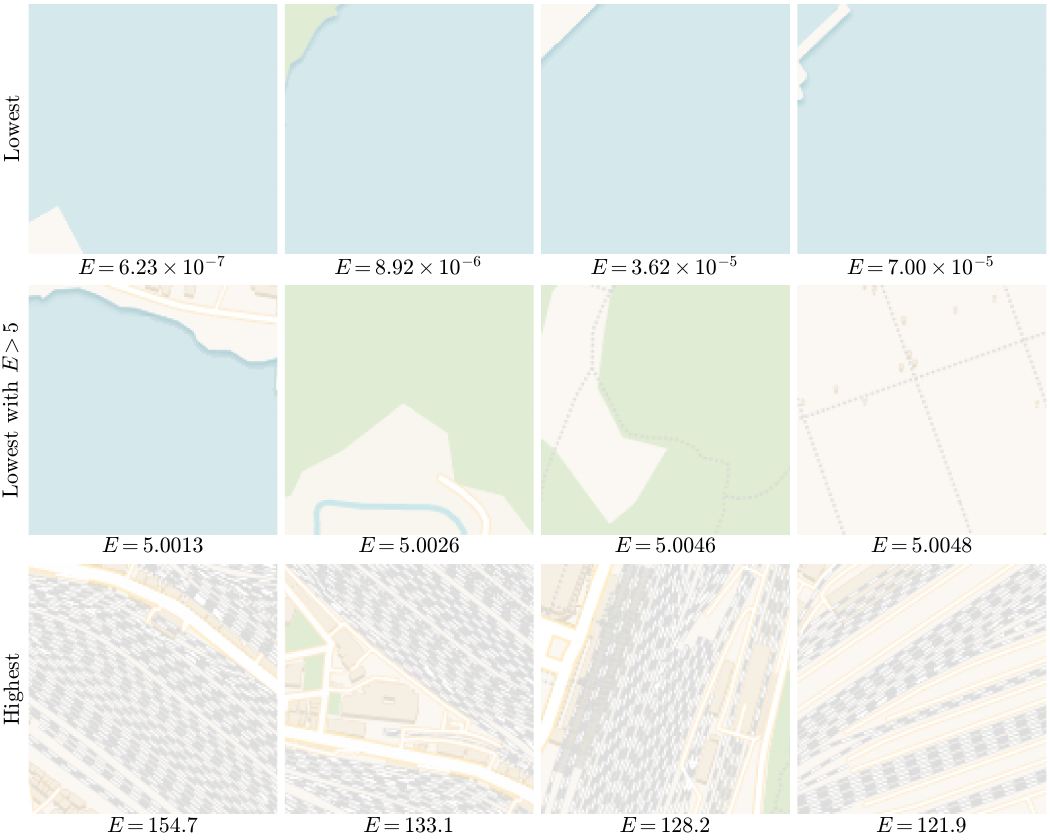}
    \caption{Four highest/lowest energy patches in the training set. The first row shows the four patches with the lowest energy values.
The second row shows the four patches with the lowest energy values among those with energy greater than 5.
The last row shows the four patches with the highest energy values. Similar to the FFHQ experiment, higher energy also corresponds to a higher complexity.
}
    \label{fig:HLmap}
\end{figure*}

A similar behavior can also be found in the map of the Tokyo area. Simpler data (for example, ocean and forest) give lower energy, and data with more detailed fine structure give higher energy (see Fig.~\ref{fig:HLmap}).

\section{Conclusion}
\label{sec:conclusion}

In this work, we investigated the emergent structure of learned action landscapes in energy-based diffusion models. Rather than treating diffusion models solely as generative samplers, we studied the geometric organization encoded in the learned energy landscape itself. By interpreting the learned distribution through an action-functional perspective, we showed that intrinsic properties of datasets become directly accessible at the distribution level.

In particular, we demonstrated that symmetry-preserving transformations leave the energy spectrum approximately invariant, while symmetry-breaking operations induce systematic deformations of the learned landscape. Through experiments on Ising configurations, human faces, and map patches, we showed that both discrete and continuous symmetries can be quantitatively characterized directly from the learned energy distribution without explicit supervision.

Beyond symmetry, we further explored the geometric and topological structures encoded in the learned landscape. We showed that training data lie near local minima of the learned action, while Hessian response surfaces reveal stable geometric structures associated with the underlying data manifold. The nontrivial behavior of Euler-characteristic filtrations further suggests that the learned energy landscape contains robust topological organization beyond sample-level statistics.

We also investigated effective descriptions of the learned landscape through low-order operator expansions (Appendix~\ref{app:derivative_expansion}). Although the dominant structure can be captured by relatively simple effective terms, residual deviations indicate the presence of richer nonlocal correlations that cannot be fully reduced to finite-order local theories. This observation suggests that energy-based diffusion models naturally encode multi-scale structures within complex datasets.

Using the renormalization-group diffusion model (RGDM), we further showed in Appendix~\ref{Sec.6} that the learned action retains the approximate horizontal-reflection symmetry of faces along the forward RG flow, whereas the mismatch under vertical reflection remains visible until the flow approaches its Gaussian endpoint, paralleling symmetry-preserving renormalization-group evolution in theoretical physics. This provides additional evidence that diffusion processes admit a natural interpretation in terms of coarse-graining and effective representations of data distributions.

Overall, our results suggest that energy-based diffusion models naturally learn structured action landscapes over datasets, providing a bridge between generative modeling, geometry, topology, and field-theoretic descriptions of complex systems. We believe this perspective opens new directions for understanding generative models beyond sample generation, including the study of emergent structures, collective organization, and effective dynamics in learned data distributions.

\begin{acknowledgments}
We thank Gert Aarts, Yuto Ashida, Xingyu Guo, Kanta Masuki, Shuzhe Shi, and Masato Taki for helpful discussions. We especially thank Zhe Wang for his comments on the symplectic structure of planetary motion.
L.W. thanks Yin Jiang, Lianyi He, Lei Wang, and Kai Zhou for early discussions on related problems in spin systems.
We thank the DEEP-IN working group at RIKEN-iTHEMS for support in the preparation of this paper.
We also thank the KEK-IPNS and SOKENDAI for their various support. This research is partially supported by Initiative on Recommendation Program for
Young Researchers and Woman Researchers, Information
Technology Center, The University of Tokyo.
L.W. and S.I. are supported by the JST ARiSE Program Japan, Grant No.~JPMJAR2633.
S.I. is also supported by JSPS KAKENHI Grant-in-Aid for Scientific Research (B), Grant No.~24K00634.
L.W. is also supported by the RIKEN-TRIP initiative (RIKEN-Quantum), JSPS KAKENHI Grant No. 25H01560, and JST-BOOST Grant No. JPMJBY24H9.

ChatGPT (OpenAI) assisted substantially with numerical cross-checks and with polishing the manuscript. All derivations, results, and statements were verified by the authors, who take full responsibility for the content.
\end{acknowledgments}

\appendix

\section{Dataset and neural-network details}
\label{NNDetials}
\subsection{Ising model}
\label{NNDetials:ising}
The Ising experiments are performed on a $32\times32$ square
lattice with periodic boundary conditions. Equilibrium
configurations are sampled using the Wolff cluster algorithm
with a ghost spin to account for the external magnetic field.
For each of the 41 field values, we generate 10,000 configurations
for training and a separate reference set of equal size.
The resulting training and reference sets each contain
410,000 configurations.

A single model is trained jointly over all field values.
We parameterize $v_\theta$ by a U-Net conditioned on diffusion
time and magnetic field, with channel widths $(64,128,128)$
and two encoder and three decoder residual blocks at each
resolution level. Circular padding preserves the periodic
boundary conditions, and the scalar potential is obtained
by summing the squared local outputs. The network contains
6.66 million trainable parameters and is optimized for
$3\times10^5$ iterations using AdamW with a learning rate of
$2\times10^{-4}$ and a batch size of 128.

\subsection{FFHQ and Tokyo maps}
\label{NNDetials:FFHQ&map}

For both image datasets, we use a time-conditioned U-Net with
channel widths $(128,256,256,256)$, two encoder and three decoder
residual blocks per resolution level, and self-attention at the
second resolution level and the bottleneck.
Global average pooling and a linear layer followed by squaring
produce $S_\theta$. The network contains 35.89 million trainable
parameters.

We use 70,000 FFHQ images at $64\times64$ resolution and 500,000
Tokyo map images at $128\times128$ resolution. Both models are trained using Adam. The FFHQ model is trained with a learning rate of
$10^{-4}$ for approximately $4.40\times10^6$ iterations.
The Tokyo map model is trained for approximately
$3.10\times10^6$ iterations with a learning rate of $10^{-4}$
and a configured batch size of 128.
All images are used for training, with no held-out test split.

\section{Sample generation with RGDM}

\subsection{Face generation trajectories}

\begin{figure*}[htbp]
    \centering
    \includegraphics{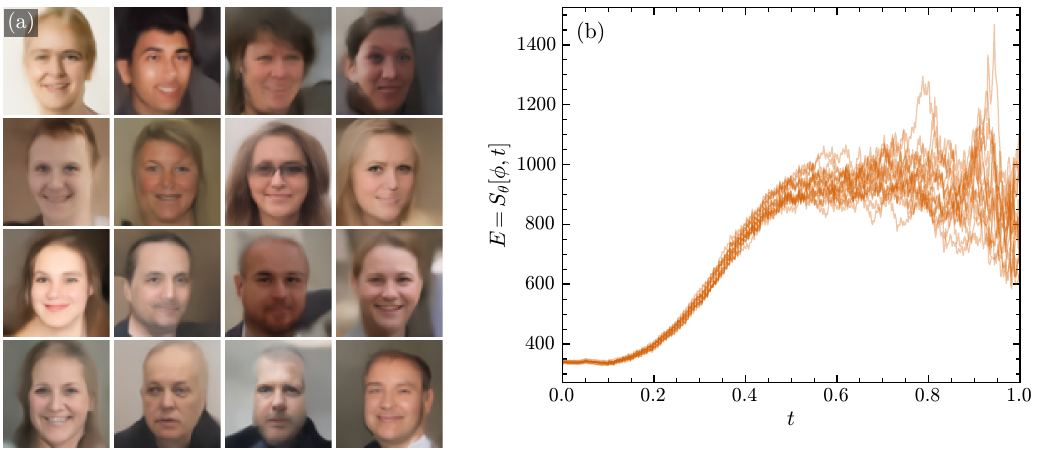}
    \caption{Sixteen generated human faces and the corresponding energy trajectories.
    (a) Sixteen human faces generated by the trained model.
    (b) Corresponding energy trajectories $E=S_\theta[\phi,t]$ over the generation, which runs from $t=1$ to $t=0$.}
    \label{fig:traj_gen}
\end{figure*}

Here we present representative results of the well-trained face generation model in Fig.~\ref{fig:traj_gen}. 
During the generation process, the energy distribution gradually narrows from an initially wide spread, indicating a progressive concentration of samples toward high-probability regions.

As explained in Sec.~\ref{Sec.2}, the additive freedom $S_\theta\rightarrow S_\theta+C(t)$ leaves the score and probability distribution unchanged, so the absolute energy values along a generation trajectory are not directly comparable across diffusion times.

\subsection{Tokyo map generation}

\begin{figure}[htbp]
    \centering
    \includegraphics{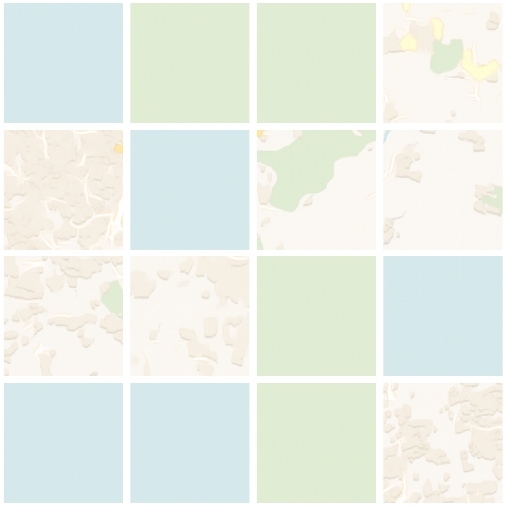}
    \caption{Sixteen generated examples of Tokyo-area map patches.}
    \label{fig:tokyo_Gen}
\end{figure}

Here, we present samples generated by the RGDM model under our setup (see Fig.~\ref{fig:tokyo_Gen}). The generator successfully captures diverse terrain types in the dataset, including urban areas, water bodies, and forests. However, accurately modeling sharp right-angle structures and coherent road connectivity in urban regions remains challenging for diffusion models in the absence of strong inductive biases. Addressing these limitations typically requires careful architectural design and extensive model tuning, which are beyond the scope of this work.

\section{Formulation of the renormalization-group diffusion model}
\label{sec:rgdm}
We summarize the forward and reverse processes of RGDM following Ref.~\cite{masuki2025generative}. For the probability functional $p_\Lambda[\phi]=e^{-S_\Lambda[\phi]}/Z_\Lambda$ associated with the Polchinski partition functional, Eq.~\eqref{RGZ} in Appendix~\ref{Sec.6}, we introduce the logarithmic RG time through $\Lambda_t=\Lambda_0e^{-t/\tau}$. The rescaled distribution $p_t[\phi]=c_\Lambda p_\Lambda[K_\Lambda^{1/2}\phi]$, with normalization factor $c_\Lambda$, then obeys the Fokker--Planck equation~\cite{Polchinski:1983gv,cotler2023renormalization}
\aln{
\partial_t p_t[\phi]
= -\frac{1}{2}\int \frac{d^d k}{(2\pi)^d}
\,G_0(k)\frac{\partial_t K_t(k)}{K_t(k)}
\frac{\delta^2 p_t[\phi]}{\delta\phi_k\,\delta\phi_{-k}}
\\-\int \frac{d^d k}{(2\pi)^d}
\frac{\delta}{\delta\phi_k}
\left(
\frac{1}{2}\frac{\partial_t K_t(k)}{K_t(k)}
\phi_k\,p_t[\phi]
\right).
}

Here $G_0(k)=v/(k^2+m^2)$ is the free propagator. On the pixel lattice, the modes are represented by the discrete cosine transform (DCT), with $k^2=k_x^2+k_y^2$ for images.

In this basis, the continuous-time forward process corresponding to the Fokker--Planck equation is~\cite{masuki2025generative}
\begin{equation}
\begin{aligned}
\mathrm{d}\phi_k
={}&\frac{1}{2}\,\partial_t\ln K_t(k)\,\phi_k\,\mathrm{d}t\\
&+\sqrt{-G_0(k)\,\partial_t\ln K_t(k)}\;\mathrm{d}W_{t,k},
\end{aligned}
\label{eq:rgdm_sde}
\end{equation}
where the $W_{t,k}$ are independent standard Wiener processes. The drift suppresses modes as the running cutoff decreases, while the mode-dependent noise replaces them by Gaussian free-field fluctuations.

Because $K_t(k)$ and $G_0(k)$ depend only on the momentum magnitude $|k|$, this process commutes with transformations that permute DCT modes at fixed $|k|$ and possibly flip their signs. These include reflections, rotations by $90^\circ$ on a square lattice, and the global sign flip $\phi\to-\phi$. If the initial data distribution is invariant under such a transformation, its invariance is preserved at every $t$. Translations commute with the forward process only approximately, because the DCT imposes reflecting boundary conditions.

We discretize the RG time into steps $t=1,\ldots,T$. At each $t$, the forward process adds colored Gaussian noise $\xi_{tk}=\sqrt{\bar{\beta}_{tk}}\epsilon_k$, where $\epsilon_k\sim\mathcal{N}(0,1)$. The denoiser $\xi_{\theta k}$ predicts this added noise. In our energy-based model, the prediction follows from the score $s_{\theta k}=-\partial S_\theta/\partial\phi_{tk}$ in the DCT basis:
\begin{equation}
\begin{aligned}
\xi_{\theta k}(\phi_t,t)
&=-\bar{\beta}_{tk}\,s_{\theta k}(\phi_t,t)\\
&=\bar{\beta}_{tk}\,
\frac{\partial S_\theta(\phi_t,t)}{\partial\phi_{tk}}.
\end{aligned}
\end{equation}
With this definition, the forward process reads~\cite{masuki2025generative}
\begin{align}
\phi_{tk} &= \sqrt{\bar{\alpha}_{tk}}\,\phi_{0k}
+ \sqrt{\bar{\beta}_{tk}}\,\epsilon_k\,,
\end{align}
and also the reverse process
\begin{align}
\phi_{t-1,k} &=
\frac{1}{\sqrt{\alpha_{tk}}}
\Bigl(
\phi_{tk}
- \frac{\beta_{tk}}{\bar{\beta}_{tk}}
\,\xi_{\theta k}(\phi_t,t)
\Bigr)
\nonumber\\
&\quad+ \sqrt{\beta_{tk}}\,\epsilon_k\,,
\end{align}
where the Gaussian variables are independent across modes and redrawn at each reverse step. The coefficients in both processes are determined by the RG cutoff:
\begin{align}
\bar{\alpha}_{tk} &= K_t(k), \\
\alpha_{tk} &=
\begin{cases}
K_t(k) & (t = 1) \\
\dfrac{K_t(k)}{K_{t-1}(k)} & (t = 2, \ldots, T)
\end{cases}, \\
\bar{\beta}_{tk} &= \dfrac{v}{k^2 + m^2}\left(1-\bar{\alpha}_{tk}\right), \\
\beta_{tk} &= \dfrac{v}{k^2 + m^2}\left(1-\alpha_{tk}\right),  \\
K_t(k) &= \dfrac{r_{tk}}{1 + r_{tk}}, \qquad
r_{tk} = r\!\left(\dfrac{k^2}{\Lambda_t^2}\right), \\
\Lambda_t &= \Lambda_0 e^{-t/\tau}.
\end{align}
The regulator $r$ specifies the cutoff profile, $\Lambda_0$ and $\tau$ set its initial scale and decay rate, $v$ sets the noise scale, and $m$ regularizes the zero mode. Sampling follows the reverse updates from $t=T$ to $t=0$; the normalized diffusion time used in the plots is $t/T$.

\section{Symmetry along the renormalization-group diffusion trajectory}
\label{Sec.6}
RG flows have been extensively studied in many settings~\cite{Polchinski:1983gv,Wetterich:1992yh,kopietz2010introduction,iso2019density,iso2018scale,Dupuis:2020fhh,cotler2023renormalization}. The preservation of a symmetry depends on whether its transformation commutes with the chosen coarse-graining.
The renormalization group (RG) provides a systematic framework for effectively integrating the interaction information from high-energy degrees of freedom into a low-energy description. In terms of the partition functional, this procedure can be expressed as follows:
\aln{- \Lambda \frac{d}{d\Lambda} Z_\Lambda[J] = C_\Lambda\, Z_\Lambda[J],}
where
\begin{widetext}
\aln{
Z_\Lambda[J] :=& \int [d\phi]\,
\exp\left\{
- \frac{1}{2} \int \frac{d^d p}{(2\pi)^d}\,
\phi(p)\phi(-p)\,(p^2 + m^2)\,K_\Lambda^{-1}(p^2)
+ J(p)\phi(-p)
- S_{\mathrm{int},\Lambda}[\phi]
\right\},
\label{RGZ}
}
\end{widetext}
and $K_\Lambda(p^2)$ is a cutoff function that equals 1 for $p^2 < \Lambda^2$ and asymptotically approaches 0 for $p^2 > \Lambda^2$.

In RGDM, the forward process gradually replaces high-momentum data modes by Gaussian free-field fluctuations as the running cutoff decreases. The infrared endpoint is a Gaussian free field with momentum-dependent variance $G_0(k)=v/(k^2+m^2)$ (Appendix~\ref{sec:rgdm}).

\begin{figure}[htbp]
    \centering
    \includegraphics{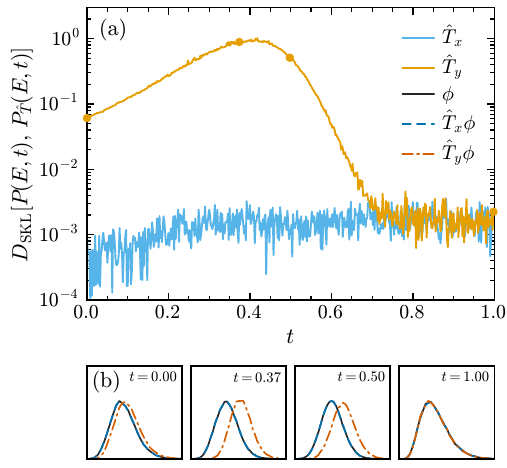}
\caption{Visualization of the RGDM forward process.
(a) Symmetrized KL (SKL) divergence between the energy spectra $P(E,t)$ and $P_{\hat{T}}(E,t)$, evaluated along the forward process for the original FFHQ dataset and its reflections $\hat{T}_x$ and $\hat{T}_y$. The reflections act on the initial configurations.
The diffusion time is normalized to $t \in [0,1]$, where $t=0$ corresponds to the original data distribution and $t=1$ corresponds to the Gaussian free-field endpoint with momentum-dependent variance (Appendix~\ref{sec:rgdm}).
For $\hat{T}_x$, $D_{\mathrm{SKL}}$ stays near $10^{-3}$ at all $t$, while for $\hat{T}_y$ it falls to the same level for $t\gtrsim0.7$.
This level is set by the finite number of samples.
(b) $P(E,t)$ at the times marked in (a).
Each panel has its own energy range, since $S_\theta[\phi,t]$ is defined only up to a $t$-dependent constant.
Horizontal reflection gives nearly matching energy spectra throughout the flow. The mismatch under vertical reflection persists at intermediate times and falls to the finite-sample level as the flow approaches its Gaussian endpoint.}
\label{fig:forward_SKL}
\end{figure}

Since the RGDM forward process commutes with the reflections $\hat{T}_x$ and $\hat{T}_y$, the spectrum test can be repeated at every diffusion time $t$, corresponding to every RG scale. A related scale-resolved comparison of coarse-grained model and target distributions has been proposed to evaluate generative samplers in lattice field theory~\cite{Iso:2026giq}. We apply each reflection to the initial FFHQ configurations, evolve the original and reflected ensembles with the same forward process, and compare the spectra of $S_\theta(\phi,t)$ using $D_{\mathrm{SKL}}$. Commutation ensures that reflecting before or after the forward evolution gives the same distribution. The results are shown in Fig.~\ref{fig:forward_SKL}.

For $\hat{T}_x$, $D_{\mathrm{SKL}}$ remains at the finite-sample level of about $10^{-3}$ throughout the flow. For $\hat{T}_y$, it starts at order $10^{-2}$, rises to order unity near $t\approx0.4$, and falls to the same finite-sample level for $t\gtrsim0.7$ as the flow approaches its Gaussian free-field endpoint. These spectra are consistent with approximate horizontal-reflection symmetry at all scales, whereas the mismatch under vertical reflection remains detectable until the flow approaches the endpoint.

The intermediate-time rise of the spectral divergence does not imply that the asymmetry of the full configuration distribution grows under coarse-graining. For the exact forward process, the data-processing inequality makes $D_{\mathrm{SKL}}(p_t\Vert p_t^{\hat{T}})$ non-increasing, where $p_t^{\hat{T}}$ is the reflected configuration distribution. Mapping configurations to the scalar energy can only reduce this divergence. However, the energy map $S_\theta(\phi,t)$ changes with $t$, so the spectral divergence need not be monotonic. Its peak may reflect greater sensitivity to large-scale facial orientation after ultraviolet fluctuations are suppressed.

\section{Topological analysis via the Euler characteristic}
\label{app:euler_topology}

In this appendix, we describe the numerical procedure used to extract topological information from the diagonal component of the Hessian matrix of the learned action. The goal of this analysis is to characterize the geometric and topological structure encoded in the second-order response surface associated with each data sample.

The diagonal component
\begin{equation}
\mathcal{H}_i(x) \equiv H_i(x,x)
\end{equation}
measures the local second-order response of the learned action to an infinitesimal perturbation at pixel $x$. Since $\mathcal{H}_i(x)$ has the same spatial dimensionality as the original image, it naturally defines a two-dimensional scalar field over the image manifold.

Figure~\ref{fig:2-orderD} shows several examples of these Hessian response surfaces. One observes that the dominant facial structures remain visible even after taking the second-order derivative of the learned action, suggesting that the Hessian encodes nontrivial geometric information about the data manifold.

\subsection{Thresholded topological filtration}

To quantify the topology of the Hessian response surface, we construct a thresholded binary filtration. For a normalized Hessian field
\begin{equation}
\tilde{\mathcal{H}}_i(x)
=
\frac{\mathcal{H}_i(x)-\mathcal{H}_{\min}}
{\mathcal{H}_{\max}-\mathcal{H}_{\min}},
\end{equation}
we define the binary mask
\begin{equation}
B_t(x)=
\Theta\bigl(\tilde{\mathcal{H}}_i(x)-t\bigr),
\end{equation}
where $t\in[0,1]$ is the threshold parameter and $\Theta$ denotes the Heaviside step function.

As the threshold varies continuously from low to high values, the binary mask evolves through a sequence of topological transitions. This procedure is analogous to a filtration process in topological data analysis~\cite{carlsson2009topology,adler2007random}, as used for physical field configurations in Refs.~\cite{Cole:2017kve,Cole:2020hjx,Sale:2021xsq,Sale:2022qfn,Crean:2024nro}.

Before evaluating the topology, the Hessian surface is smoothed using a Gaussian filter,
\begin{equation}
\mathcal{H}^{(\sigma)}_i(x)
=
\int d^2y\,
G_\sigma(x-y)\mathcal{H}_i(y),
\end{equation}
where
\begin{equation}
G_\sigma(x)
=
\frac{1}{2\pi\sigma^2}
\exp\left(-\frac{|x|^2}{2\sigma^2}\right)
\end{equation}
is the Gaussian kernel. This smoothing suppresses ultraviolet pixel-level noise and stabilizes the subsequent topological observables.

\subsection{Euler characteristic}

For each threshold $t$, we compute the Euler characteristic
\begin{equation}
\chi(t)=\beta_0(t)-\beta_1(t),
\end{equation}
where:
\begin{itemize}
    \item $\beta_0$ denotes the number of connected components,
    \item $\beta_1$ denotes the number of holes or non-contractible loops.
\end{itemize}

Operationally, the connected components are identified using standard connected-component labeling algorithms, while the Euler characteristic is computed directly from the binary image topology.

The full topological profile of a sample is therefore represented by the threshold-dependent curve
\begin{equation}
\chi_i(t),
\qquad t\in[0,1].
\end{equation}

\begin{figure*}[htbp]
    \centering
    \includegraphics{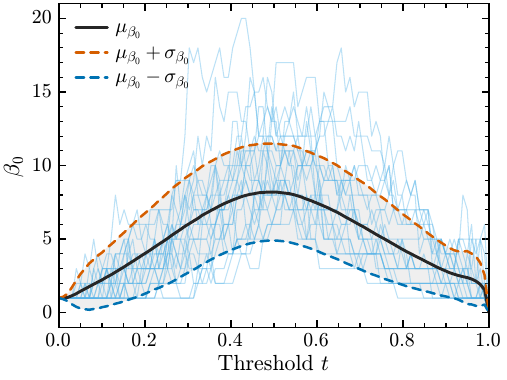}
    \includegraphics{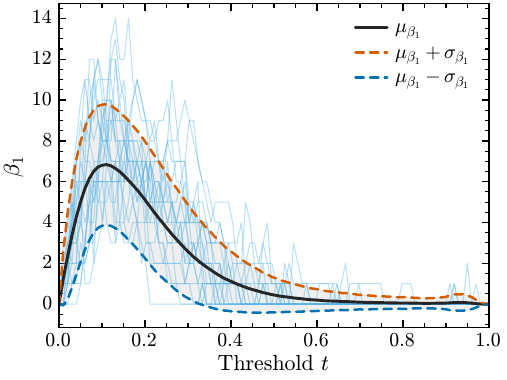}
    \caption{Threshold-dependent Betti number curves.
    Left: connected components $\beta_0(t)$.
    Right: loop structures $\beta_1(t)$.}
    \label{fig:betti_curves}
\end{figure*}

The resulting Euler characteristic curves for different samples are shown in Fig.~\ref{fig:Euler_topo}. We observe that the topology of the Hessian response surface evolves nontrivially under threshold deformation. In particular, regions associated with facial structures such as eyes, nose, and mouth generate stable connected domains over a broad threshold range. The Betti numbers $\beta_0(t)$ and $\beta_1(t)$ entering $\chi(t)$ are shown separately in Fig.~\ref{fig:betti_curves}.

\subsection{Numerical implementation}

The numerical implementation proceeds as follows:
\begin{enumerate}
    \item Load the diagonal Hessian response map stored in a tensor file.
    \item Normalize the response into the interval $[0,1]$.
    \item Apply Gaussian smoothing to reduce high-frequency fluctuations.
    \item Generate binary masks for a sequence of thresholds $t$.
    \item Compute the connected components and Euler characteristic for each threshold.
    \item Construct the topological trajectory $\chi(t)$.
\end{enumerate}

The analysis was implemented using \texttt{PyTorch}, \texttt{NumPy}, \texttt{SciPy}, and \texttt{scikit-image}. The Euler characteristic was evaluated using the \texttt{euler\_number} routine in \texttt{scikit-image}, while connected components were computed using \texttt{scipy.ndimage.label}.

\begin{figure}[t]
    \centering
    \includegraphics{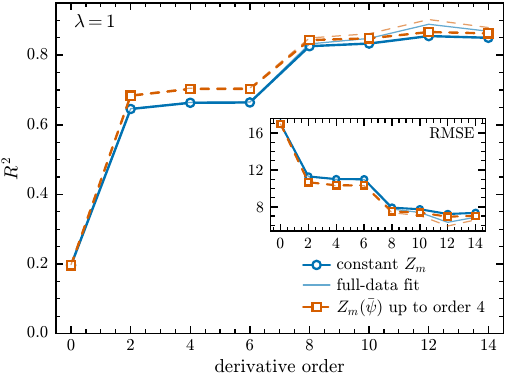}
\caption{Agreement between the effective action $S_N$ and the learned action $S_\theta$ as a function of the highest derivative order $N$.
Thick lines give $R^2$ for images left out of the fit, and thin lines the fit to all images.
Circles use constant couplings $Z_m$, and squares let $Z_m$ depend on $\bar\psi$ up to fourth order.
The inset shows the RMSE.
}
    \label{fig:eft_regression}
\end{figure}

\begin{figure*}[t]
    \centering
    \includegraphics{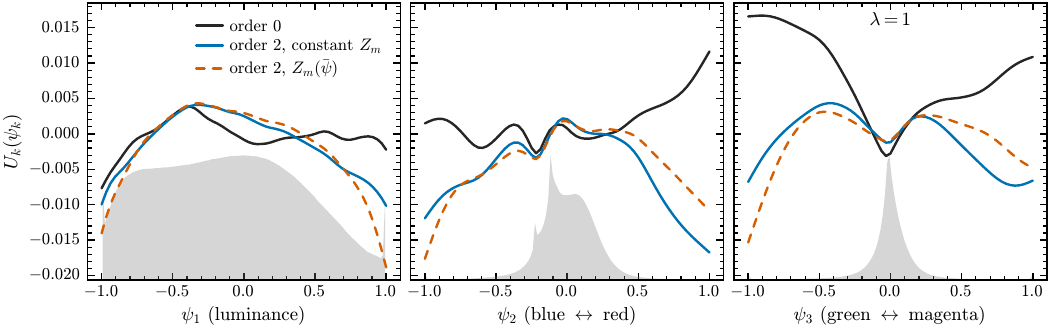}
\caption{Potentials $U_k(\psi_k)$ of the luminance and the two chromatic fields, for $N=0$ and for $N=2$ with constant and field-dependent $Z_m$.
Each $U_k$ is shifted to vanish on average over the data.
The gray background is the distribution of single-pixel values.
}
    \label{fig:eft_potential}
\end{figure*}

\begin{figure*}[t]
    \centering
    \includegraphics{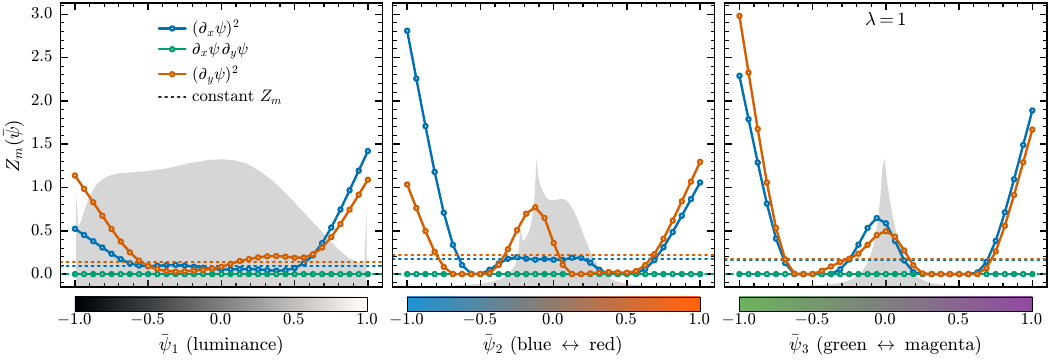}
\caption{Field-dependent wave-function renormalization $Z_m(\bar\psi)$ of the second-order operators at $N=2$.
Dotted lines give the constant $Z_m$ of the fit with constant couplings.
The mixed term $\partial_x\psi\,\partial_y\psi$ is not a square and vanishes by construction.
The color bars show the color along each field direction, and the gray background is the distribution of single-pixel values.
}
    \label{fig:eft_zm}
\end{figure*}

\section{Diagonal Hessian of a lattice action}
\label{Sec.sensi}

In this appendix, we show that the diagonal component of the Hessian corresponds to the second-order derivative of the potential up to a constant shift.

Consider a real scalar field $\phi_x$ on a $d$-dimensional hypercubic
lattice with lattice spacing $a=1$. A
general action with a field-independent quadratic kernel can be written as
\begin{equation}
 S[\phi]
 =
 \frac{1}{2}\sum_{x,y}\phi_x K_{xy}\phi_y
 +V[\phi].
\end{equation}
The Hessian matrix is
\begin{equation}
 H_{xy}[\phi]
 =
 \frac{\partial^2 S[\phi]}{\partial\phi_x\,\partial\phi_y}
 =
 K_{xy}
 +
 \frac{\partial^2V[\phi]}{\partial\phi_x\,\partial\phi_y}.
\end{equation}
We define its diagonal element by
\begin{equation}
 H_x[\phi]\equiv H_{xx}[\phi],
\end{equation}
with no sum over $x$. It is given by
\begin{equation}
 H_x[\phi]
 =
 K_{xx}
 +
 \frac{\partial^2V[\phi]}{\partial\phi_x^2}.
\label{eq:general_Hx}
\end{equation}
Introduce the negative lattice Laplacian
\begin{equation}
 (-\nabla^2)_{xy}
 =
 2d\,\delta_{xy}
 -
 \sum_{\mu=1}^{d}
 \left(
 \delta_{y,x+\hat\mu}
 +
 \delta_{y,x-\hat\mu}
 \right).
\end{equation}
For
\begin{equation}
 S[\phi]
 =
 \frac{1}{2}\sum_{x,y}\phi_x (-\nabla^2)_{xy}\phi_y
 +V[\phi],
\end{equation}
one obtains
\begin{equation}
 H_x[\phi]
 =
 2d
 +
 \frac{\partial^2V[\phi]}{\partial\phi_x^2}.
\end{equation}

\section{Local derivative expansion of the learned action}
\label{app:derivative_expansion}

\begin{figure*}[t]
    \centering
    \includegraphics{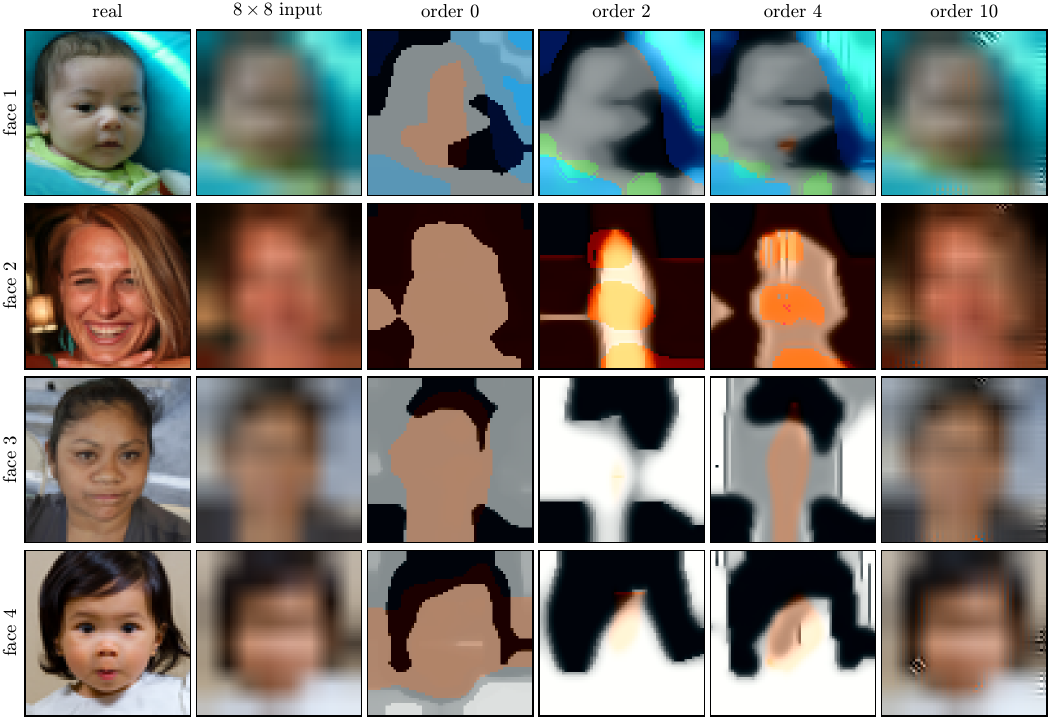}
\caption{Zero-temperature gradient flow of the effective action $S_N$.
Each row starts from a face (first column) reduced to $8\times8$ resolution and interpolated back to $64\times64$ (second column).
The other columns show the field after $3000$ steps for $N=0$, $2$, $4$ and $10$.
A soft wall keeps $\psi_k$ inside $[-1,1]$, and for $N\ge2$ a barrier keeps the sum of each operator over the image within the range it takes on the data.
}
    \label{fig:eft_ode}
\end{figure*}

Sections~\ref{Sec.4} and~\ref{Sec.5} examined the symmetries and the local geometry of the learned action. We now ask what kind of action it is by comparing it with a local derivative expansion, the standard form of an effective field theory.

We test how well a local action with a finite number of derivatives reproduces the learned action $S_\theta[\phi]$ of the FFHQ model.
The three color channels are strongly correlated, so we expand in their principal components.
These are a luminance field $\psi_1$ and two chromatic fields $\psi_2$ (blue to red) and $\psi_3$ (green to magenta), each rescaled so that the data fill the interval $[-1,1]$.
The effective action is written as a gradient expansion,
\begin{equation}
\begin{aligned}
S[\psi]={}&\sum_{k=1}^{3}\int d^2x\,\Bigl[U_k(\psi_k)\\
&+\sum_{m}Z^{(k)}_m(\psi_k)\,\mathcal{O}_m(\partial\psi_k,\partial^2\psi_k,\dots)\Bigr].
\end{aligned}
\label{eq:effective_regression}
\end{equation}
Here $U_k$ is the potential of $\psi_k$.
Each $\mathcal{O}_m$ is a product of derivatives of $\psi_k$ with the coupling $Z^{(k)}_m(\psi_k)$, such as $(\partial_x\psi)^2$, $\partial_x\psi\,\partial_y\psi$ and $(\partial_y\psi)^2$ with two derivatives, or $(\partial_x^2\psi)^2$ and $(\partial_x\psi)^2(\partial_y\psi)^2$ with four.
Operators that differ by a total derivative are counted once.
The truncation $S_N$ keeps the operators with up to $N$ derivatives.
On the pixel lattice the derivatives become finite differences, and $Z^{(k)}_m$ is evaluated at the mean $\bar\psi_k$ of the field over the pixels that enter $\mathcal{O}_m$.
In the fits $Z^{(k)}_m$ is either a constant or, for operators with up to four derivatives, a function of $\bar\psi_k$.
At orders $2$, $4$ and $N$ only squares of products with $Z^{(k)}_m\ge0$ are kept, and the orders in between carry couplings of either sign.
The potentials and couplings follow from a least-squares fit of $S_N$, up to an additive constant, to $S_\theta$ on the training images, with a penalty $\lambda\int(f'')^2$ on the curvature of every function $f$ and $\lambda=1$.
We measure the agreement by
\begin{equation}
\begin{aligned}
\mathrm{RMSE}^2&=\frac{1}{M}\sum_{i=1}^{M}\bigl(S_\theta[\phi_i]-S_N[\phi_i]\bigr)^2,\\
R^2&=1-\mathrm{RMSE}^2/\sigma_\theta^2,
\end{aligned}
\label{eq:rmse_eft}
\end{equation}
where $\sigma_\theta^2$ is the variance of $S_\theta$ over the $M$ training images.
Each $S_N[\phi_i]$ comes from a fit that did not use the image $\phi_i$.

Figure~\ref{fig:eft_regression} shows $R^2$ as a function of $N$.
The potential alone accounts for about a fifth of the variance of $S_\theta$.
The second-order gradient terms raise $R^2$ to about two thirds, the largest gain of any single order.
Squares at orders four and six add little.
A second rise appears at $N=8$, where the sixth-order operators are no longer the highest order and enter with either sign.
Beyond this $R^2$ levels off near $0.85$.
The fit to all images lies only slightly higher, so the plateau is a limit of the local operator basis.
Field-dependent couplings improve $R^2$ a little at low orders, and the gain shrinks at high orders.

The fitted potentials are shown in Fig.~\ref{fig:eft_potential}.
In all three fits the chromatic potentials $U_2$ and $U_3$ have a narrow valley at colorless pixels, $R=G=B$.
Faces with many colorless pixels indeed have lower $S_\theta$ than average.
Toward the ends of each axis few pixels constrain $U_k$, and its shape there depends on the truncation.
With gradient terms it bends down, which makes saturated colors cheap.

Figure~\ref{fig:eft_zm} shows the field-dependent wave-function renormalization $Z_m(\bar\psi)$ of the second-order operators.
It varies strongly with the local field and differs between the $x$ and $y$ directions.
In the chromatic fields it peaks near colorless values of $\bar\psi$, so the action penalizes color gradients inside nearly colorless regions.
Toward saturated values $Z_m$ grows for both $x$ and $y$.

\begin{figure*}[t]
    \centering
    \includegraphics{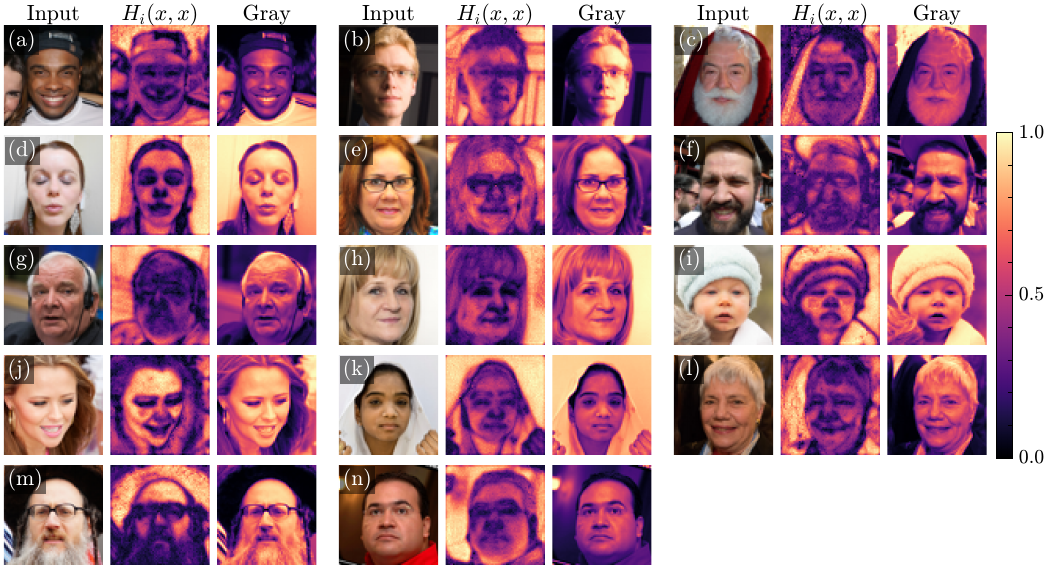}
    \caption{Comparison between Hessian-based sensitivity and grayscale processing for representative facial images. For each sample, the original RGB image, the diagonal Hessian response $H_i(x,x)$, and the corresponding grayscale result are shown from left to right. 
    The sensitivity maps display pronounced spatially interconnected structures around facial features, whereas the grayscale results are mainly governed by local intensity variations. The clear difference between the two representations suggests that the Hessian response captures nontrivial structural information beyond that directly inherited from image intensity.
}
    \label{fig:Euler_topo_examples}
\end{figure*}

To see what the fitted action does away from the data, we follow the zero-temperature gradient flow $\partial_t\psi_k=-\delta S_N/\delta\psi_k$ from coarse-grained faces (Fig.~\ref{fig:eft_ode}).
At $N=0$ each pixel slides into a valley of $U_k$, and the image breaks into a few flat colors.
At $N=2$ and $4$ the field forms large uniform domains of saturated color, and only the coarse outline of the face survives.
At $N=10$ the field barely moves within the same number of steps, apart from checkerboard patterns on the lattice scale.
In every case $S_N$ ends below its value on almost all training faces, yet no facial detail appears.

A local action with a finite number of derivatives thus reproduces most of the energy differences between faces, and most of that already at second order.
The remainder does not shrink with the order.
It points to nonlocal correlations in $S_\theta$ that finite-order local operators cannot express.
The fit also fixes $S_N$ only on the data.
Away from the data its low-energy configurations are not faces, so the truncated action describes the energies of faces without generating them.

\section{Comparison of diagonal Hessian maps and grayscale images}
As an additional comparison, we examine the diagonal Hessian response together with a grayscale representation of the same input images, as shown in Fig.~\ref{fig:Euler_topo_examples}. While the grayscale maps mainly reflect the local intensity distribution and preserve only the direct appearance of the facial images, the Hessian-based sensitivity maps exhibit substantially richer spatial variations and interconnected response patterns. In particular, pronounced structures emerge around characteristic facial regions and often extend across spatially separated areas, which are not reproduced by the corresponding grayscale maps. This comparison provides further evidence that the sensitivity encoded in $H_i(x,x)$ is not a trivial consequence of the original pixel intensities, but instead reflects nontrivial structural information encoded in the learned action.

\newpage
\bibliography{ref}

\end{document}